\documentclass[11pt]{article}
\usepackage[utf8]{inputenc}
\usepackage[T1]{fontenc}
\usepackage[a4paper,margin=1in]{geometry}
\usepackage{amsmath,amssymb,amsthm}
\usepackage{booktabs}
\usepackage{graphicx}
\usepackage{placeins}
\usepackage{hyperref}
\hypersetup{hidelinks}
\usepackage{enumitem}
\usepackage[expansion=false]{microtype}
\usepackage[numbers,sort&compress]{natbib}
\usepackage{authblk}

\newtheorem{theorem}{Theorem}
\newtheorem{proposition}[theorem]{Proposition}
\newtheorem{corollary}[theorem]{Corollary}

\theoremstyle{remark}
\newtheorem{remark}[theorem]{Remark}

\title{Genetic Risk and Threshold-Crossing Times in a Model of Alzheimer's Disease Progression}
\author[1]{Hsuan-Wei Lee\thanks{Corresponding author. Email: hsl324@lehigh.edu}}
\author[2]{Ruey-An Shiu}
\affil[1]{College of Health, Lehigh University, Bethlehem, PA, USA}
\affil[2]{Department of Electrical and Computer Engineering, Carnegie Mellon University, Pittsburgh, PA, USA}
\date{}

\graphicspath{{figures/}}
\newcommand{\ADreview}[1]{#1}

\begin{document}
\maketitle

\begin{abstract}
We study when a dimensionless burden index first reaches a prescribed threshold in a three-level ordinary differential equation model of Alzheimer's disease progression. The model incorporates a normalized genetic-risk parameter and time-dependent vascular and lifestyle protection. For the clearance-free Level 1 model, in which vascular and lifestyle protection are both held at zero, the crossing time is explicit and diverges logarithmically as the genetic-risk parameter approaches the critical value from above; with baseline clearance, this critical value shifts from $G_c(0)\mathrel{\ADreview{\approx}}0.357$ to $G_c\approx 0.363$. When protection builds over time, the initial burden and the protective transient together determine whether a crossing occurs before the system settles. We prove that the full amyloid--tau--neurodegeneration cascade reduces exactly to the scalar Level 1 equation on its globally attracting equilibrium manifold, with lumped coefficients absorbing the cascade pathway parameters. At the illustrative parameter values, sustained maximal combined vascular and lifestyle protection places the long-run equilibrium below the threshold across the modeled risk range. We establish first-passage stability for a small-noise Skorokhod reflected extension under a uniform crossing condition, with $L^2$ bounds obtained via a Burkholder--Davis--Gundy argument. Pontryagin's minimum principle characterizes the necessary conditions for optimal time-varying controls; in one numerical scenario, a computed open-loop dual-control schedule lowers the cumulative burden-and-effort objective by 15.4\% relative to the best constant pair found numerically. A univariate sensitivity analysis identifies the genetic coefficient $\theta_G$ and the relaxation rate $\lambda_N$ as the two dominant parameters at a reference state with small nonzero vascular and lifestyle protection.
\end{abstract}


\section{Introduction}
\label{sec:intro}

Alzheimer's disease is the most common cause of dementia and affects tens of millions of people worldwide \citep{Alzheimer2024Facts}. The number of cases is expected to rise sharply as populations age, making prevention a public-health priority of the first order. Yet the disease is not simply an inevitable consequence of aging. Epidemiological evidence now points to a set of modifiable risk factors, from vascular health and physical activity to social engagement and education, that together account for a substantial fraction of attributable risk \citep{Livingston2020,Livingston2024}. At the same time, genetic factors, most prominently the APOE$\varepsilon$4 allele and polygenic risk scores aggregating \ADreview{common variants}, \ADreview{are associated with the risk of developing Alzheimer's disease} \citep{Corder1993,Bellenguez2022}. The fundamental question is then how genetic predisposition and modifiable factors combine to determine the length of the window in which intervention can delay or avert disease.

Mathematical models of neurodegeneration have approached this question from several directions. Early work by Hao and Friedman used a system of partial differential equations to describe amyloid and tau dynamics together with the inflammatory responses that amplify neuronal loss \citep{Hao2016}. \ADreview{Other} models \ADreview{motivated by the amyloid cascade hypothesis} tracked the spreading of toxic protein aggregates along white-matter tracts, drawing on the prion-like propagation hypothesis, \ADreview{as well as the diffusion of soluble amyloid-$\beta$ through tissue and the spread of neuronal dysfunction between neighboring regions} \citep{Hardy2002,Fornari2019,Bertsch2017,Bertsch2021}. Graph-based formulations that treat the brain as a network then made it possible to study how the connectome architecture shapes the spatio-temporal pattern of protein aggregation and spread \citep{Bertsch2023,Brennan2025}. \ADreview{Earlier work has} contributed to understanding Alzheimer's as a progressive dynamical system, but quantifying the interaction between genetic risk and modifiable protective factors in a tractable closed-form way has remained difficult \citep{Moravveji2024Review}.

The amyloid cascade hypothesis, \ADreview{proposed by} Hardy and Higgins and later elaborated by Hardy and Selkoe, identifies amyloid-$\beta$ accumulation as the initiating event in a chain \ADreview{involving tau hyperphosphorylation, tangle formation, synaptic failure, and neuronal death} \citep{HardyHiggins1992,Hardy2002}. Biomarker studies captured in the Alzheimer's Disease Neuroimaging Initiative and codified in the Jack biomarker models \ADreview{suggest} that amyloid deposition \ADreview{may precede} clinical symptoms \ADreview{by up to two decades} \citep{Jack2010,Jack2013}. The Clinical Dementia Rating scale offers a standardized way to map \ADreview{cognitive and functional impairment} to clinical stages \citep{Morris1993}. These observations motivate a model in which the transition through a mild cognitive impairment proxy is the primary observable, rather than the underlying molecular events themselves.

Optimal control has become an important tool for translating mathematical models of disease into actionable treatment strategies. For Alzheimer's specifically, Hao, Lenhart, and Petrella showed that personalized anti-amyloid therapies derived from Pontryagin's \ADreview{maximum} principle can substantially reduce \ADreview{amyloid-$\beta$ burden} in a fitted ODE model \citep{Hao2022}; Bulai et al.\ applied related control methods to monomer and oligomer degradation in an Alzheimer's ODE model \ADreview{\citep{Bulai2025}}. Similar variational approaches have been applied to \ADreview{cancer chemotherapy scheduling} \ADreview{\citep{Fister2000JMB}}. The theoretical foundation rests on the classical theory developed by Pontryagin et al.\ and Fleming and Rishel, as well as more recent texts that present the Hamiltonian machinery in a form accessible for biological applications \citep{Pontryagin1962,FlemingRishel1975,LenhartWorkman2007,Liberzon2011}. A key practical constraint is that any intervention \ADreview{may need to} be calibrated to an individual's genetic risk profile, since the optimal timing and intensity of protective measures depend strongly on the underlying dynamics.

Stochastic models offer a complementary perspective on biological noise and variability in onset times. Stochastic differential equations driven by Wiener processes \ADreview{can model} the random fluctuations in protein concentrations, synaptic connectivity, and metabolic state that make individual trajectories diverge from the population mean \citep{Oksendal2003,KaratzasShreve1991}. \ADreview{Skorokhod reflection} provides a natural way to confine these processes to physiologically meaningful bounded domains, with absorbing boundaries representing irreversible terminal states \citep{IkedaWatanabe1989,RevuzYor1999}. For first-passage problems, the Burkholder--Davis--Gundy inequality gives \ADreview{moment bounds for the supremum of the martingale term}, linking pathwise and mean-square estimates in a way that supports practical statements about how noise shifts the onset time \citep{RevuzYor1999}. The resulting framework also connects to the optimal stochastic control literature, where the Hamiltonian structure is modified to account for the quadratic variation term \citep{Pham2009}.

Clinical trials provide the empirical grounding for any such model. The FINGER trial demonstrated that a two-year multidomain intervention targeting diet, exercise, cognitive training, and vascular monitoring produced measurable benefits in cognitive performance in an at-risk elderly population \citep{Ngandu2015}. The SPRINT MIND trial found that intensive blood pressure control significantly reduced mild cognitive impairment incidence, with a numerical reduction in probable dementia that did not reach statistical significance \citep{SPRINT2019}. \ADreview{The two trials thus reported benefits on different cognitive outcomes.} \ADreview{We hypothesize that} individuals at higher genetic risk may require earlier or more intensive intervention to achieve the same degree of protection. Quantifying this heterogeneity is precisely what our model is designed to do.

Sensitivity analysis is an essential step between model formulation and clinical interpretation. Local perturbation methods and global approaches such as Sobol indices and partial rank correlation coefficients each reveal different aspects of how parameter uncertainty propagates to model outputs \citep{Sobol2001,Saltelli2002,Saltelli2010,Marino2008,Saltelli2004}. For Alzheimer's models, Moravveji and colleagues have \ADreview{reviewed sensitivity analyses in existing models and} carried out systematic sensitivity studies \citep{Moravveji2024Review,Moravveji2025}. Our sensitivity analysis uses a univariate $\pm 25\%$ perturbation scheme evaluated at a reference with both protective states engaged, which reveals a rank ordering that changes substantially when protection is absent, illustrating how the importance of different parameters depends on the intervention regime.

Our model is situated within the broader mathematical biology literature on systems with structured protective interactions and threshold dynamics. The analysis of \ADreview{thresholds} and equilibrium manifolds \ADreview{draws on dynamical systems methods used in population biology} \citep{Kuznetsov2004,Strogatz2018,Diekmann2010}. \ADreview{Prior work} on phase boundaries and critical transitions in coupled dynamical systems provides further conceptual grounding for the threshold geometry we describe here \citep{LeeLi2025BMB,LeeHuangMalik2026CSF}. The cascade lumping result, which reduces a three-state amyloid--tau--neurodegeneration system to a scalar equation on its equilibrium manifold, parallels dimensional reduction strategies used in network-based disease models \citep{LeeMalikShiMucha2019PRE}. The optimal control formulation for the vascular and lifestyle interventions also shares structure with timing-sensitive epidemic control problems studied in the epidemiological literature \citep{WangWangLee2027AMM}.

We ask how genetic risk and the buildup of protection affect the time to a prescribed burden threshold. We derive a closed-form prevention window $W(G)$ whose logarithmic singularity at the critical genotype $G^* \mathrel{\ADreview{\approx}} 0.357$ (clearance-free reference case; full-model value $G_c \approx 0.363$) gives a mathematically precise account of why prevention timelines are compressed for high-risk individuals. We prove that the full amyloid--tau cascade reduces exactly to our scalar model on a globally attracting manifold, with lumped parameters that can be related to measurable cascade quantities. We establish Level 2 and Level 3 separatrices that bound the set of initial states \ADreview{for} which \ADreview{$N(T)\le N_\mathrm{crit}$}, and we show that at the illustrative parameter values sustained maximal combined protection places the equilibrium below the threshold across the entire modeled risk range. We provide a stochastic $L^2$ comparison theorem and a first-passage stability corollary that quantify how small biological noise perturbs the deterministic window. Finally, we derive the Pontryagin necessary conditions for the time-varying optimal control and compute numerical solutions, and we report a sensitivity analysis that identifies the parameters most likely to repay further measurement effort.

The paper is organized as follows. Section~\ref{ssec:model} describes the three-level ODE model and defines all state variables. Section~\ref{ssec:params} presents the baseline parameter calibration and Table~\ref{tab:baseline}. Section~\ADreview{\ref{ssec:cascade} introduces the framework for reducing the amyloid--tau cascade to the Level 1 model.} The stochastic framework and optimal control problem are set out in Sections~\ref{ssec:sde_setup} and~\ADreview{\ref{ssec:opt_setup}}, and the numerical methods are described in Section~\ref{ssec:numerics}. The main analytic results follow in the Results section. We conclude with a discussion of model limitations and directions for future work.

\section{Methods}

We build the model in three stages. We first state the deterministic three-level ODE system and describe how each state variable is motivated by the underlying biology. We then show how \ADreview{Level 1} arises as an exact reduction of a fuller amyloid--tau--neurodegeneration cascade. Finally, we embed the deterministic model in a stochastic framework using Skorokhod reflection, and state the associated optimal-control problem. All state variables are dimensionless normalized indices, and time is measured in years from a reference age of 40 \citep{Jack2010,Hao2016}.

\subsection{Three-level dynamical model}
\label{ssec:model}

The central quantity is a dimensionless neural-burden index $N(t) \in [0,1]$, which tracks the burden of neurodegeneration in a single individual. The value $N=0$ represents the model's healthy baseline, $N=1$ represents complete neurodegeneration, and $N_\mathrm{crit}=1/2$ is the prescribed model threshold that serves as a proxy for the mild cognitive impairment stage. The parameter $G \in [0,1]$ is a normalized model risk parameter, treated as fixed for each individual, which is conceptually analogous to a continuous polygenic risk index \citep{Bellenguez2022}.

The model is organized into three nested levels. Level 1 captures the genotype-driven baseline trajectory. Level 2 adds a vascular protective state $V \in [0,V_\mathrm{max}]$ governed by a control $u_V \in [0,1]$, motivated by evidence that \ADreview{intensive} blood pressure control reduces mild cognitive impairment incidence \citep{SPRINT2019,Livingston2024}. Level 3 adds a lifestyle quality state $L \in [0,1]$ under control $u_L \in [0,1]$, capturing the multidomain lifestyle interventions studied in the FINGER trial \citep{Ngandu2015}. Each simpler level is recovered from the next by holding the added state at its uncontrolled baseline. The notation $V$ and $L$ refers throughout to normalized model indices in which $0$ marks the least protective state and the maximum marks the \ADreview{ideal protective state}.

\paragraph{Level 1.}
\begin{equation}
\frac{dN}{dt} = \lambda_N\bigl(N_\infty(G) - N\bigr) - \delta_N\,h(N),
\qquad N(0) = N_0,
\label{eq:L1}
\end{equation}
with
\[
N_\infty(G) = \sigma_\kappa(\theta_0 + \theta_G G),
\qquad
\sigma_\kappa(z) = \frac{1}{1 + e^{-\kappa z}},
\qquad
h(N) = N(1 - N)^3.
\]
The first term on the right drives $N$ toward the \ADreview{genotype-dependent target} $N_\infty(G) \in (0,1)$ at rate $\lambda_N$. The sigmoid $\sigma_\kappa$ maps the linear genetic-risk index to a probability-like \ADreview{burden target}; the steepness parameter $\kappa$ controls the sharpness of the transition. The second term $-\delta_N h(N)$ is a phenomenological clearance term that reduces burden when both $N$ and the available healthy tissue are present, motivated by the brain's \ADreview{microglial} clearance mechanisms \citep{Hao2016}. The function $h(N) = N(1-N)^3$ vanishes at the boundaries $N \in \{0,1\}$ and attains its maximum $27/256$ at $N = 1/4$.

At all model levels, the differential equation governs the biologically active region $0 \le N < 1$. The state $N = 1$ represents complete, irreversible neurodegeneration and is treated as absorbing: once a trajectory reaches it, $N$ is held at $1$ thereafter. For deterministic trajectories starting from $N_0 < 1$, the inward drift as $N \to 1^-$ prevents any trajectory from reaching this boundary in finite time, so this convention does not alter interior solutions or their threshold-crossing times.

\paragraph{Level 2 (vascular).}
\begin{equation}
\frac{dV}{dt} = -\alpha_V V + \beta_V u_V(t)(V_\mathrm{max} - V),
\qquad
N_\infty(G, V) = \sigma_\kappa(\theta_0 + \theta_G G - \theta_V V),
\label{eq:L2}
\end{equation}
with the $N$-equation otherwise unchanged from Level 1. The term $-\alpha_V V$ represents gradual age-related vascular decline, while $\beta_V u_V(V_\mathrm{max} - V)$ models an intervention whose marginal return diminishes as $V$ approaches its ceiling. The protective coefficient $\theta_V > 0$ means that higher vascular health shifts the \ADreview{sigmoid target} downward, reducing the rate at which $N$ accumulates.

\paragraph{Level 3 (dual).}
\begin{equation}
\frac{dL}{dt} = -\alpha_L L + \beta_L u_L(t)(1 - L),
\quad
N_\infty(G, V, L) = \sigma_\kappa(\theta_0 + \theta_G G - \theta_V V - \theta_L L).
\label{eq:L3}
\end{equation}
Vascular and lifestyle protection enter additively in the sigmoid argument. This additive structure is a deliberate parsimony choice: it keeps the model analytically tractable while reflecting the epidemiological finding that distinct modifiable risk domains \ADreview{contribute to} dementia risk \citep{Livingston2020,Livingston2024}. The notation $N$ refers to the same dimensionless quantity at every level; $V$ and $L$ resolve successive layers of protective mechanism.

\subsection{Baseline parameters}
\label{ssec:params}

The baseline parameter values are listed in Table~\ref{tab:baseline}. This is an illustrative parameterization chosen so that the net relaxation rate $\mu_N = \lambda_N - \delta_N/4 = 0.0375$\,yr$^{-1}$ is strictly positive, confirming the \ADreview{contraction} condition $\lambda_N > \delta_N/4$. The relative influence of each \ADreview{tested} parameter is assessed by the sensitivity analysis in Table~\ref{tab:sens}.

The relaxation rate $\lambda_N = 0.040$\,yr$^{-1}$ sets the timescale $1/\lambda_N = 25$\,yr over which $N$ \ADreview{relaxes toward its target in the absence of clearance}. Because $W \propto \lambda_N^{-1}$ in the clearance-free case, this rate is among the most influential parameters at every baseline we examined. The clearance strength $\delta_N = 0.010$\,yr$^{-1}$ fixes the amplitude of the \ADreview{clearance term}; its destabilizing contribution to the linear part of the vector field is bounded \ADreview{above} by $\delta_N/4$ through the inequality $h'(N) \ge -1/4$. The sigmoid steepness $\kappa = 4$ is an illustrative choice that determines how sharply the sigmoid target $N_\infty(G)$ responds to changes in $G$.

We set $\theta_0 = -1$ and $\theta_G = 2.8$ in the illustrative parameterization. These values determine the clearance-free threshold $G_c(0) \mathrel{\ADreview{\approx}} 0.357$, and $\theta_0$ coincides with the cascade-lumped intercept derived analytically in \S\ADreview{\ref{ssec:lump}}. We hold $\theta_0$ fixed in the sensitivity analysis. The sensitivity experiment in Table~\ref{tab:sens} produces a full low-to-high swing of approximately 26\,yr at $G = 0.7$, confirming that the genetic coefficient is the dominant driver of intervention timing \ADreview{at the reference $V=L=0.10$}.

The protective coefficients $\theta_V = 2$ and $\theta_L = 1.5$ act through the maximum-intervention asymptotes $V^{\ast\ast} = \beta_V V_\mathrm{max}/(\alpha_V + \beta_V) = 0.8$ and $L^{\ast\ast} = \beta_L/(\alpha_L + \beta_L) = 8/13 \approx 0.615$. The resulting sigmoid-argument shifts are $\theta_V V^{\ast\ast} = 1.6$ and $\theta_L L^{\ast\ast} \approx 0.92$, which are comparable in magnitude under the baseline calibration, so neither protective channel dominates the other at maximum intervention. The natural-decay e-folding times are $1/\alpha_V = 50$\,yr and $1/\alpha_L = 20$\,yr, while the maximum-intervention relaxation times are roughly 10 and 7.7\,yr respectively. The initial values $V_0 = 0.5$, $L_0 = 0.3$, and $N_0 = 0.05$ define the reference state at age 40, chosen to reflect a population whose protective states are partially engaged but not at maximum. The analysis horizon $T_\mathrm{obs} = 60$\,yr spans ages 40 to 100; the separatrix figure alone uses the shorter horizon $T = 50$\,yr to keep the \ADreview{curves visually distinguishable}.

\begin{table}[htbp]
\centering
\begin{tabular}{@{}lll@{}}
\toprule
\textbf{Parameter} & \textbf{Value} & \textbf{Interpretation} \\
\midrule
$\lambda_N$ & $0.040~\mathrm{yr}^{-1}$ & $N$ relaxation rate \\
$\delta_N$  & $0.010~\mathrm{yr}^{-1}$ & phenomenological clearance strength \\
$\kappa$    & $4.0$ & sigmoid steepness \\
$\theta_0$  & $-1.00$ & intercept held fixed in the sensitivity analysis \\
$\theta_G$  & $+2.80$ & genetic coefficient \\
$\theta_V$  & $+2.00$ & vascular protection coefficient \\
$\theta_L$  & $+1.50$ & lifestyle protection coefficient \\
$N_0$       & $0.05$ & initial neurodegeneration (age 40) \\
$N_\mathrm{crit}$ & $0.50$ & dimensionless MCI-proxy threshold \\
\midrule
$\alpha_V$  & $0.020~\mathrm{yr}^{-1}$ & natural vascular decline \\
$\beta_V$   & $0.080~\mathrm{yr}^{-1}$ & vascular intervention recovery \\
$V_\mathrm{max}$  & $1.00$ & maximum vascular health \\
$V_0$       & $0.50$ & initial vascular health \\
\midrule
$\alpha_L$  & $0.050~\mathrm{yr}^{-1}$ & natural lifestyle decay \\
$\beta_L$   & $0.080~\mathrm{yr}^{-1}$ & lifestyle intervention efficacy \\
$L_0$       & $0.30$ & initial lifestyle quality \\
\midrule
$T_\mathrm{obs}$ & $60$\,yr & analysis horizon (ages 40--100) \\
\bottomrule
\end{tabular}
\caption{Baseline parameter set. The intercept $\theta_0$ is held fixed in the sensitivity analysis.}
\label{tab:baseline}
\end{table}

\subsection{Reduction of an illustrative amyloid--tau cascade}
\label{ssec:cascade}

The Level 1 equation \eqref{eq:L1} contains neither amyloid-$\beta$ nor tau explicitly, which might appear to be a limitation given their central role in the amyloid cascade hypothesis \citep{Hardy2002}. We show, however, that \eqref{eq:L1} is the exact restriction of a fuller three-state cascade to its globally attracting equilibrium manifold in the $(A,\ADreview{T_{\mathrm{agg}}})$ plane. This provides a formal justification for working with the reduced model: any trajectory of the cascade system converges to the manifold exponentially fast, and on the manifold the dynamics are identical to those of \eqref{eq:L1} with lumped parameters that absorb the cascade pathway algebraically.

With $A(t) \ge 0$ denoting the amyloid-$\beta$ burden and $\ADreview{T_{\mathrm{agg}}}(t) \ge 0$ the tau aggregate, the cascade system is
\begin{equation}
\begin{aligned}
\frac{dA}{dt} &= p_A(G) - q_A A, \qquad p_A(G) = p_{A0} + p_{AG} G,\\
\frac{d\ADreview{T_{\mathrm{agg}}}}{dt} &= p_T A - q_T \ADreview{T_{\mathrm{agg}}},\\
\frac{dN}{dt} &= \lambda_N\!\left[\sigma_\kappa\bigl(\theta_0^\mathrm{full} + \theta_A A + \theta_T \ADreview{T_{\mathrm{agg}}} + \theta_G^\mathrm{full} G\bigr) - N\right] - \delta_N h(N),
\end{aligned}
\label{eq:cascade}
\end{equation}
which encodes the directed pathway $G \to A \to \ADreview{T_{\mathrm{agg}}} \to N$ \ADreview{as a modeling assumption motivated by the amyloid cascade hypothesis, with a single tau burden variable that does not distinguish neuropathological stages} \citep{Braak1991,Hardy2002}. Here $p_{A0}$ is the baseline amyloid production rate, $p_{AG}$ captures the genotype-dependent excess production, $q_A$ and $q_T$ are clearance rates, and $p_T$ governs tau production driven by amyloid burden. The coefficients $\theta_A$ and $\theta_T$ translate amyloid and tau levels into the sigmoid argument that drives $N$. Under the condition $q_A, q_T > 0$, all deviations of $(A, T_{\mathrm{agg}})$ from the equilibrium manifold decay exponentially (Theorem~\ref{thm:lump}). The state $N=1$ remains a separate absorbing terminal state by convention.

\subsection{Stochastic setup}
\label{ssec:sde_setup}

\ADreview{We assume that biological noise} from fluctuations in protein concentrations, synaptic connectivity, and metabolic state causes individual trajectories to diverge from the population mean. We capture this by embedding the Level 3 system in a stochastic framework using Skorokhod-reflected SDEs \citep{IkedaWatanabe1989,RevuzYor1999}. This is a natural choice for processes constrained to physiological intervals, as the regulator terms keep state variables within their bounds \ADreview{by acting only at the reflecting boundaries} \citep{KaratzasShreve1991}.

Fix a stochastic basis $(\Omega, \mathcal{F}, \{\mathcal{F}_t\}_{t \ge 0}, \mathbb{P})$ satisfying the usual conditions, carrying independent standard Wiener processes $W^N$, $W^V$, and $W^L$. The admissible class $\mathcal{U}$ consists of progressively measurable control processes $(u_V, u_L): [0, T_\mathrm{obs}] \times \Omega \to [0,1]^2$. The stochastic comparison theorems below are stated for the stochastic system driven alongside its zero-noise comparison system by the same realized control process.

\paragraph{Mixed reflecting--absorbing SDE.} The protective states $V$ and $L$ \ADreview{follow It\^o diffusions with reflection} at both ends of their physiological intervals in the Skorokhod sense \ADreview{\citep{Oksendal2003,IkedaWatanabe1989}}. For an interval $\ADreview{[y_-,y_+]}$ and a continuous semimartingale $\ADreview{\chi}$ \ADreview{with $\chi_0\in[y_-,y_+]$}, the Skorokhod problem seeks a triple $(Y, \ADreview{\ell^-}, \ADreview{\ell^+})$ satisfying $Y_t = \ADreview{\chi}_t + \ADreview{\ell^-}_t - \ADreview{\ell^+}_t \in \ADreview{[y_-,y_+]}$, where the continuous non-decreasing regulators \ADreview{start at zero and} increase only on $\{Y=\ADreview{y_-}\}$ and $\{Y=\ADreview{y_+}\}$ respectively. Neurodegeneration has a qualitatively different boundary condition: biological irreversibility means $N$ is reflected only at the lower boundary $N=0$ and is absorbed at $N=1$. We define the absorption time $\tau_1 := \inf\{\ADreview{0\le t\le T_\mathrm{obs}} : N_t = 1\}$. The Level 3 state equations are
\begin{equation}
\begin{aligned}
dV_t &= \ADreview{f_V}(V_t, u_V)\,dt + \sigma_V\,dW^V_t + d\ell^{0,V}_t - d\ell^{V_\mathrm{max}, V}_t, & V_t \in [0, V_\mathrm{max}],\\
dL_t &= \ADreview{f_L}(L_t, u_L)\,dt + \sigma_L\,dW^L_t + d\ell^{0,L}_t - d\ell^{1,L}_t, & L_t \in [0,1],\\
dN_t &= \ADreview{f_N}(N_t,V_t,L_t)\,dt+\sigma_N\,dW^N_t+d\ell^{0,N}_t,
& 0\le t<\tau_1,\quad N_t\in[0,1),\\
N_t &= 1, & t\ge\tau_1,
\end{aligned}
\label{eq:mixed_boundary_SDE}
\end{equation}
with drift functions $\ADreview{f_V} = -\alpha_V V + \beta_V u_V(V_\mathrm{max}-V)$, $\ADreview{f_L} = -\alpha_L L + \beta_L u_L(1-L)$, and $\ADreview{f_N} = \lambda_N(N_\infty(G,V,L)-N) - \delta_N h(N)$. The lower regulator $\ell^{0,N}$ increases only on $\{N_t = 0\}$ and only before $\tau_1$; there is no upper reflecting regulator for $N$. Since paths are continuous and $N_0 < N_\mathrm{crit} < 1$, first passage through $N_\mathrm{crit}$ necessarily precedes absorption at $N=1$, so the freezing convention does not affect first-passage times.

\paragraph{First-passage time.} The primary observable is
\[
\tau := \inf\{\ADreview{0\le t\le T_\mathrm{obs}} : N_t \ge N_\mathrm{crit}\},
\qquad
\tau_T := \tau \wedge T_\mathrm{obs},
\]
\ADreview{where $\inf\varnothing=+\infty$ and $\tau_T$ is} a bounded $\{\mathcal{F}_t\}$-stopping time. Path continuity and $N_\mathrm{crit} < 1$ imply $\tau < \tau_1$ on $\{\tau < \infty\}$.

\subsection{Optimal control}
\label{ssec:opt_setup}

For the deterministic Level 3 control problem, we seek controls that minimise cumulative pathology subject to a quadratic effort penalty \citep{LenhartWorkman2007,FlemingRishel1975}:
\begin{equation}
J[u_V, u_L] = \int_0^T \bigl[N(t) + \alpha_u(u_V^2 + u_L^2)\bigr]\,dt,
\qquad u_V, u_L : [0,T] \to [0,1],
\label{eq:OCP}
\end{equation}
with $\alpha_u = 0.05$ and $T = T_\mathrm{obs} = 60$\,yr. The linear term in $N(t)$ accumulates disease burden over the horizon; the quadratic penalty on the controls discourages saturated effort and allows interior-arc solutions that differ qualitatively from bang-bang controls. The box constraints $u_V, u_L \in [0,1]$ reflect the fact that any clinical intervention has a \ADreview{maximum attainable intensity}. The Hamiltonian is
\begin{equation}
\mathcal{H} = N + \alpha_u(u_V^2 + u_L^2) + p_L\,\dot L + p_V\,\dot V + p_N\,\dot N,
\label{eq:Hamiltonian}
\end{equation}
in which $(\dot L, \dot V, \dot N)$ denote the state-equation right-hand sides and $(p_L, p_V, p_N)$ are the co-state variables. Pontryagin's minimum principle \citep{Pontryagin1962,Liberzon2011} then supplies the necessary optimality conditions stated in Theorem~\ref{thm:pmp}. Strict convexity of $\mathcal{H}$ in the controls for fixed state and co-state guarantees that the pointwise minimizer is unique. Because the full problem is non-convex in the states, the minimum principle \ADreview{gives necessary conditions that do not by themselves certify global optimality}; the collocation residuals measure how accurately the boundary value problem was solved, not whether the extremal is globally optimal.

\subsection{Numerical implementation}
\label{ssec:numerics}

\ADreview{Deterministic initial-value trajectories} are integrated using an adaptive Runge--Kutta--Dormand--Prince scheme (RK45) at relative tolerance $10^{-10}$ and absolute tolerance $10^{-12}$; threshold crossing times are located by continuous event interpolation between steps. For the autonomous Level 1 system, \ADreview{the first-passage time, when finite, can be computed} without \ADreview{ODE} integration via the quadrature $W = \int_{N_0}^{N_\mathrm{crit}} [\lambda_N(N_\infty - N) - \delta_N h(N)]^{-1}\,dN$; we use this formulation for the sensitivity calculations to avoid any accumulation of \ADreview{ODE} integration error. The on-manifold agreement between the full cascade \eqref{eq:cascade} and the lumped model \eqref{eq:L1} reported in Table~\ref{tab:lump} reaches the numerical-integration tolerance at every tested genotype.

The sensitivity analysis fixes $G = 0.7$ and $V = L = 0.10$ as the reference state, perturbs each \ADreview{tested} parameter by $\pm 25\%$ independently, recomputes $W$ via the quadrature, and ranks parameters by the low-to-high swing in $W$. The choice $V = L = 0.10$ ensures that the protective coefficients $\theta_V$ and $\theta_L$ contribute to $N_\infty$ and therefore appear in the sensitivity ranking; at $V = L = 0$ their influence is exactly zero by construction. We discuss how the ranking changes with the reference protective state in \S\ref{ssec:sens}. \ADreview{This one-at-a-time analysis does not quantify interactions among parameters as global sensitivity methods can} \citep{Saltelli2010,Marino2008}.

The Monte Carlo experiment is the Level 1 specialization with $V = L = 0$ and noise only in $N$. We use projected Euler--Maruyama with step size $\Delta t = 0.01$\,yr,
\[
\widetilde{N}_{k+1} = N_k + \ADreview{f_N}(N_k, V_k, L_k)\,\Delta t + \sigma_N\sqrt{\Delta t}\,\ADreview{\varepsilon_k^N},
\quad \ADreview{\varepsilon_k^N} \overset{\text{iid}}{\sim} \mathcal{N}(0,1),
\]
followed by the boundary projection $N_{k+1} = \min(\max(\widetilde{N}_{k+1}, 0), 1)$ and absorption at $N = 1$. We simulate $n = 10{,}000$ paths per $(G, \sigma_N)$ over $T_\mathrm{obs} = 60$\,yr using a PCG64 random number generator with seed $\lfloor 10^5 G + 10^3 \sigma_N \rfloor$. At each time step, an independent standard normal variate is drawn for each path, including paths that have already been absorbed. Passage is recorded at the first grid point at or above $N_\mathrm{crit}$. First-passage times that do not occur within the observation window are administratively right-censored; Table~\ref{tab:sde} reports quantiles conditional on observed passage, with censored and absorbed fractions listed separately. The Kaplan--Meier estimator is used for Figure~\ref{fig:stoch}, with ranges reported as distributional percentiles. A step-size refinement check at $\Delta t = 0.04, 0.02, 0.01, 0.005$ \ADreview{assesses sensitivity to the time step}.

The Pontryagin state--co-state boundary value systems are solved using SciPy's \texttt{solve\_bvp}, an adaptive collocation method, starting from a uniform 601-node mesh with tolerance $10^{-8}$ and a maximum of 30,000 nodes. The initial state guesses are constant at the prescribed initial conditions; the co-state guesses are linear functions satisfying the terminal sign pattern established in Corollary~\ref{cor:cosign}. Solutions are evaluated on 6,001 uniformly spaced points. For comparison, constant Level 2 controls are optimized over a grid of step size 0.01, and the best constant Level 3 pair is located by Nelder--Mead initialized at $(0.6, 0.6)$ with parameter and objective tolerances $10^{-10}$. Collocation residuals are reported alongside the numerical results to quantify accuracy. \ADreview{An alternative used in an Alzheimer's treatment model is the forward--backward sweep method} \citep{Hao2022}.

\section{Results}

The results are organized into four groups. The first establishes a closed-form prevention window and characterizes how clearance perturbations shift the crossing time. The second proves that the full amyloid--tau--neurodegeneration cascade reduces exactly to the Level 1 equation on its equilibrium manifold. The third develops the Level 2 and Level 3 separatrices, together with \ADreview{deterministic contraction and $L^2$ bounds} for the stochastic model. The fourth derives necessary conditions for time-varying optimal controls and reports numerical solutions. \ADreview{The deterministic theorems and propositions} are proved analytically and illustrated using the baseline parameters in Table~\ref{tab:baseline}. The optimal-control analysis applies Pontryagin's minimum principle \citep{Pontryagin1962,FlemingRishel1975,Liberzon2011}. The stochastic bounds rest on the Burkholder--Davis--Gundy inequality \citep{RevuzYor1999,KaratzasShreve1991}. The sensitivity analysis follows \ADreview{a univariate perturbation protocol, whose results depend on the reference point} \citep{Marino2008,Saltelli2004}.

\subsection{Closed-form prevention window}

We begin with the simplest case, setting the clearance strength $\delta_N = 0$ so that the Level 1 equation becomes a linear first-order ODE. This allows an exact, closed-form solution for the time at which $N(t)$ first crosses the MCI-proxy threshold $N_\mathrm{crit}$.

\begin{theorem}[Closed-form window length, $\delta_N = 0$]
\label{thm:W}
Suppose $\delta_N=0$ and $N_0<N_\mathrm{crit}<N_\infty(G)$. Then the first-passage time to $N_\mathrm{crit}$ is
\begin{equation}
W(G) = \frac{1}{\lambda_N}\,\log\frac{N_\infty(G) - N_0}{N_\infty(G) - N_\mathrm{crit}}.
\label{eq:W}
\end{equation}
If $\theta_G,\kappa>0$ and a point $G^\ast$ satisfying $N_\infty(G^\ast)=N_\mathrm{crit}$ lies in the closure of the calibrated domain, then $W$ is strictly decreasing and diverges logarithmically as $G\downarrow G^\ast$.
\end{theorem}

\begin{proof}
With $\delta_N = 0$, \eqref{eq:L1} becomes
\[
\dot N+\lambda_NN=\lambda_NN_\infty(G).
\]
For fixed $G$, the integrating factor $e^{\lambda_Nt}$ gives
\[
N(t)=N_\infty-(N_\infty-N_0)e^{-\lambda_Nt}.
\]
Because $N_0<N_\mathrm{crit}<N_\infty$, this trajectory is strictly increasing until it crosses $N_\mathrm{crit}$. Setting $N(W)=N_\mathrm{crit}$, rearranging
$e^{-\lambda_NW}=(N_\infty-N_\mathrm{crit})/(N_\infty-N_0)$, and taking logarithms gives \eqref{eq:W}. Differentiating \eqref{eq:W} in $G$ yields
\[
W'(G) = -\frac{1}{\lambda_N}\cdot \frac{\partial_G N_\infty\,(N_\mathrm{crit} - N_0)}{(N_\infty - N_0)(N_\infty - N_\mathrm{crit})},
\]
where $\partial_G N_\infty = \kappa\theta_G\,\sigma_\kappa(z)(1 - \sigma_\kappa(z)) > 0$. Every factor in the denominator is positive on $N_\infty > N_\mathrm{crit} > N_0$, so $W'<0$. Finally, smoothness and strict monotonicity of $N_\infty(G)$ imply
$N_\infty(G)-N_\mathrm{crit}=\partial_GN_\infty(G^\ast)(G-G^\ast)+o(G-G^\ast)$. Thus the only divergent term in \eqref{eq:W} is $-\lambda_N^{-1}\log(G-G^\ast)$, proving the logarithmic singularity.
\end{proof}

\begin{remark}[Window interpretation and full-model value]
Equation~\eqref{eq:W} applies in the clearance-free case $\delta_N=0$, where the Level 1 equation is linear and the crossing time is explicit. The singularity at $G_c(0)\mathrel{\ADreview{\approx}}0.357$ marks the boundary between individuals whose sigmoid target exceeds $N_\mathrm{crit}$ and those for whom it does not. Below $G_c(0)$, $N_\infty<N_\mathrm{crit}$ and no crossing occurs; above it, $W$ is finite and strictly decreasing. With the baseline clearance $\delta_N=0.01$, the full-model critical genotype satisfying the crossing criterion in Remark~\ref{rem:crossing} is $G_c(0.01)\approx 0.363$.
\end{remark}

\begin{figure}[htbp]
\centering
\includegraphics[width=\textwidth]{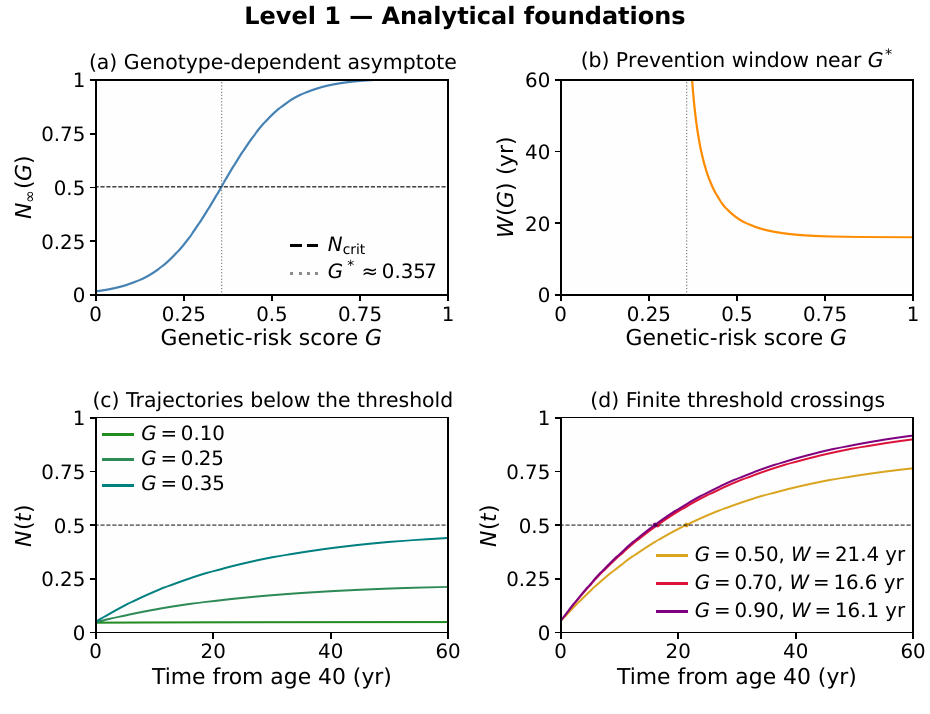}
\caption{Level 1 foundations ($\delta_N=0$). (a) Sigmoid target $N_\infty(G)$. (b) Closed-form prevention window $W(G)$ with logarithmic divergence as $G\downarrow G_c(0)\mathrel{\ADreview{\approx}}0.357$. (c) Trajectories remaining below threshold. (d) Trajectories crossing the threshold at $W(G)$.}
\label{fig:l1foundations}
\end{figure}

Figure~\ref{fig:l1foundations} displays $N_\infty(G)$ as a function of genetic risk, the logarithmic divergence of $W(G)$ near $G^\ast$, and representative trajectories both below and above the critical genotype.

\subsection{Level 1 stability}

Before extending the model to Levels 2 and 3, we confirm that the Level 1 vector field has a unique equilibrium and that all interior trajectories converge to it exponentially. This underpins the well-posedness of the threshold-crossing problem and the perturbation results that follow.

\begin{proposition}[Unique equilibrium and exponential convergence]
\label{prop:l1stab}
If \ADreview{$\delta_N\ge0$,} $\lambda_N>\delta_N/4$ and $0<N_\infty(G)<1$, \eqref{eq:L1} has a unique $N^\ast\in(0,1)$ and every solution with $N(0)<1$ satisfies
\[
|N(t)-N^\ast|\le |N(0)-N^\ast|e^{-\mu_Nt},
\qquad \mu_N:=\lambda_N-\delta_N/4.
\]
\end{proposition}

\begin{proof}
$f'(N) = -\lambda_N - \delta_N h'(N)$ with $h'(N) = (1-N)^2(1-4N)$. Since $h''(N) = -6(1-N)(1-2N)$ has its only interior zero at $N = 1/2$, comparing $h'(0) = 1$, $h'(1/2) = (1/2)^2(1 - 4\cdot\tfrac12) = -1/4$, and $h'(1) = 0$ shows $\min_{[0,1]} h' = -1/4$. Hence $f'(N) \le -\lambda_N + \delta_N/4 = -\mu_N < 0$. With $f(0) = \lambda_N N_\infty > 0$ and $f(1) = \lambda_N(N_\infty - 1) < 0$, the intermediate value theorem gives a unique zero $N^\ast \in (0,1)$. For $D:=N-N^\ast$, the mean value theorem gives $\dot D=f'(\xi)D$ and therefore $\tfrac12\tfrac{d}{dt}D^2=f'(\xi)D^2\le-\mu_ND^2$. Gr\"onwall's inequality yields $|D(t)|\le|D(0)|e^{-\mu_Nt}$.

For every non-terminal initial value, the endpoint signs keep the interior trajectory in $[0,1)$: the drift points away from both endpoints when approached from inside. Consequently the mean-value point $\xi(t)$ stays in $[0,1]$, and the derivative bound remains valid along the full interior trajectory. If the system is initialized at the terminal state $N=1$, the absorbing convention gives $N(t)\equiv1$.
\end{proof}

\begin{remark}[Absorbing terminal state]
The proposition covers only the biologically active region $N < 1$. The state $N = 1$ is treated as an absorbing terminal state and is not part of the equilibrium analysis.
\end{remark}

\begin{remark}[Crossing criterion]
\label{rem:crossing}
For $N_0 < N_\mathrm{crit}$, with the protective states fixed and $\lambda_N > \delta_N/4$, the drift $f(N)$ is strictly decreasing in $N$. The first hitting time is finite if and only if $f(N_\mathrm{crit}) > 0$, which is equivalent to
\[
N_\infty > N_\mathrm{crit} + \frac{\delta_N}{\lambda_N}\,h(N_\mathrm{crit}).
\]
When equality holds, the trajectory approaches $N_\mathrm{crit}$ asymptotically from below and never reaches it in finite time. The criterion guarantees that a finite first hitting time exists; it does not guarantee crossing within any fixed observation horizon such as 60 years.

At the baseline parameters, $h(N_\mathrm{crit}) = h(1/2) = 1/16$ and $\delta_N/\lambda_N = 1/4$, so the right-hand side is $1/2 + 1/64 = 33/64 \approx 0.515625$. This single threshold unifies the six critical values discussed in the paper: the distinction between the clearance-free critical genotype and the full-model critical genotype arises precisely from the correction term $(\delta_N/\lambda_N)h(N_\mathrm{crit})$.
\end{remark}

\subsection{Cascade lumping}
\label{ssec:lump}

The Level 1 equation does not carry amyloid-$\beta$ or tau as explicit state variables. Theorem~\ref{thm:lump} shows that this is not a limitation: the reduced model is the exact restriction of the full three-state cascade to its globally attracting equilibrium manifold. Any trajectory of the cascade converges to \ADreview{that manifold exponentially}.

\begin{theorem}[Cascade lumping]
\label{thm:lump}
Fix $G$ and assume $q_A,q_T>0$. Define $\mathcal M:=\{A=\bar A(G),\ \ADreview{T_{\mathrm{agg}}}=\ADreview{\bar T_{\mathrm{agg}}}(G)\}$, where $\bar A=(p_{A0}+p_{AG}G)/q_A$ and $\ADreview{\bar T_{\mathrm{agg}}}=p_T\bar A/q_T$. Restricted to $\mathcal M$, the cascade \eqref{eq:cascade} reduces exactly to \eqref{eq:L1} with
\begin{align}
\theta_0 &= \theta_0^\mathrm{full} + \theta_A \frac{p_{A0}}{q_A} + \theta_T \frac{p_T p_{A0}}{q_A q_T},
\label{eq:t0_lumped}\\
\theta_G &= \theta_G^\mathrm{full} + \theta_A \frac{p_{AG}}{q_A} + \theta_T \frac{p_T p_{AG}}{q_A q_T}.
\label{eq:tG_lumped}
\end{align}
Moreover, $\mathcal M$ is globally exponentially attracting.
\end{theorem}

\begin{proof}
Setting $\dot A=0$ gives $\bar A(G)=(p_{A0}+p_{AG}G)/q_A$, and then $\ADreview{\dot T_{\mathrm{agg}}}=0$ gives $\ADreview{\bar T_{\mathrm{agg}}}(G)=p_T\bar A(G)/q_T$. Substitution into the sigmoid argument yields
\[
\theta_0^\mathrm{full}
+\frac{\theta_A(p_{A0}+p_{AG}G)}{q_A}
+\frac{\theta_Tp_T(p_{A0}+p_{AG}G)}{q_Aq_T}
+\theta_G^\mathrm{full}G.
\]
Collecting the constant term and the coefficient of $G$ gives \eqref{eq:t0_lumped}--\eqref{eq:tG_lumped}, so the restricted $N$-equation is exactly \eqref{eq:L1}. Moreover $\dot A=\ADreview{\dot T_{\mathrm{agg}}}=0$ whenever $A=\bar A$ and $\ADreview{T_{\mathrm{agg}}}=\ADreview{\bar T_{\mathrm{agg}}}$, proving invariance of the manifold.

For attractivity, $a:=A-\bar A$ obeys $\dot a=-q_Aa$, hence $a(t)=a(0)e^{-q_At}$. The tau deviation satisfies
\[
\dot\varrho+q_T\varrho=p_Ta(0)e^{-q_At}.
\]
Variation of constants gives
\[
\varrho(t)=e^{-q_Tt}\varrho(0)+p_Ta(0)e^{-q_Tt}\int_0^t e^{(q_T-q_A)s}\,ds.
\]
This tends to zero exponentially (with the usual $t e^{-q_Tt}$ factor when $q_A=q_T$), establishing global attraction.
\end{proof}

\begin{remark}[Off-manifold transients]
Writing $a := A - \bar A$ and $\varrho := \ADreview{T_{\mathrm{agg}}} - \ADreview{\bar T_{\mathrm{agg}}}$ gives $\dot a = -q_A a$ and $\dot\varrho = p_T a - q_T \varrho$. Off-manifold discrepancies therefore decay at rates governed by $q_A$ and $q_T$. On $\mathcal{M}$ the reduction is exact, with no approximation error.
\end{remark}

To make the lumping concrete, we evaluate it at a specific baseline cascade parameter set.
\[
\begin{gathered}
(p_{A0},p_{AG},q_A,p_T,q_T)=(0.10,0.50,0.20,0.30,0.15),\\
(\theta_A,\theta_T,\theta_0^\mathrm{full},\theta_G^\mathrm{full})=(0.20,0.10,-1.20,1.80),
\end{gathered}
\]
Equations \eqref{eq:t0_lumped}--\eqref{eq:tG_lumped} recover the baseline parameters $(\theta_0, \theta_G) = (-1.00, 2.80)$, with equilibrium values $\bar A(G) = 0.5 + 2.5G$ and $\ADreview{\bar T_{\mathrm{agg}}}(G) = 1.0 + 5.0G$. When the cascade is initialized on its manifold, with $A(0) = \bar A(G)$ and $\ADreview{T_{\mathrm{agg}}}(0) = \ADreview{\bar T_{\mathrm{agg}}}(G)$, the full cascade and the reduced Level 1 trajectories agree to the integration tolerance over the entire 60-year horizon, as shown in Table~\ref{tab:lump}.

\begin{table}[htbp]
\centering
\begin{tabular}{@{}rrrr@{}}
\toprule
$G$ & $\bar A(G)$ & $\ADreview{\bar T_{\mathrm{agg}}}(G)$ & $\max_t |N_\mathrm{full}(t) - N_\mathrm{min}(t)|$ \\
\midrule
0.30 & 1.2500 & 2.5000 & $1.0 \times 10^{-11}$ \\
0.50 & 1.7500 & 3.5000 & $4.8 \times 10^{-11}$ \\
0.70 & 2.2500 & 4.5000 & $7.3 \times 10^{-11}$ \\
0.90 & 2.7500 & 5.5000 & $7.7 \times 10^{-11}$ \\
\bottomrule
\end{tabular}
\caption{Full cascade vs lumped model on $[0,60]$\,yr for on-manifold initialization. The listed residuals are numerical integration error. Off-manifold discrepancies decay according to Theorem~\ref{thm:lump}.}
\label{tab:lump}
\end{table}

\begin{remark}[Lumped coefficients]
\label{rem:lump_bio}
Each lumped coefficient contains three additive contributions: a direct effect, an amyloid-mediated effect, and an amyloid-to-tau-mediated effect. The variables $A$ and $\ADreview{T_{\mathrm{agg}}}$ are eliminated from the reduced model, but each coefficient retains structural information about the cascade pathway through \eqref{eq:t0_lumped}--\eqref{eq:tG_lumped}. This structure means that cascade-level biomarker data can in principle inform the choice of reduced-model parameters.
\end{remark}

\FloatBarrier
\subsection{Level 2 separatrix}

We first ask whether the burden at the end of the observation period satisfies $N(T)\leq N_\mathrm{crit}$. When vascular protection starts at its equilibrium under maximal control, the terminal-threshold boundary in the $(t,N)$ plane characterizes the states that satisfy this condition.

\begin{theorem}[Level 2 limiting separatrix, $\delta_N = 0$]
\label{thm:sep2}
Assume $u_V\equiv1$, $N(t) < 1$ throughout the horizon, and define
\[
V^{\ast\ast}:=\frac{\beta_VV_\mathrm{max}}{\alpha_V+\beta_V},
\qquad
N_\infty^{\min,\mathrm{L2}}:=N_\infty(G,V^{\ast\ast}).
\]
Then the curve
\begin{equation}
N^\ast_t = N_\infty^{\min,\mathrm{L2}}(G) + \bigl(N_\mathrm{crit} - N_\infty^{\min,\mathrm{L2}}(G)\bigr)\exp(\lambda_N(T - t)),
\label{eq:sepL2}
\end{equation}
ends at $N_T^\ast=N_\mathrm{crit}$. If $V(0)=V^{\ast\ast}$, it is exact in the sense that
\[
N(t)\le N_t^\ast\iff N(T)\le N_\mathrm{crit}.
\]
If $0\le V(0)<V^{\ast\ast}$, it gives the one-sided bound
\[
N(t)>N_t^\ast\quad\Longrightarrow\quad N(T)>N_\mathrm{crit}.
\]
\end{theorem}

\begin{proof}
\emph{Case $V(0)=V^{\ast\ast}$.} Since
$\dot V=-(\alpha_V+\beta_V)(V-V^{\ast\ast})$, this initial value gives
$V(t)=V^{\ast\ast}$ and $N_\infty=N_\infty^{\min,\mathrm{L2}}$ for all $t$.

More explicitly, starting from an arbitrary value $N(t)=x$ gives
\[
N(T)=N_\infty^{\min,\mathrm{L2}}+(x-N_\infty^{\min,\mathrm{L2}})e^{-\lambda_N(T-t)}.
\]
The coefficient of $x$ is positive, and solving $N(T)=N_\mathrm{crit}$ for $x$ gives $x=N_t^\ast$. This proves both directions of the equivalence in this case.

\emph{Case $0\le V(0)<V^{\ast\ast}$.} Here $V(t) = V^{\ast\ast} + (V(0) - V^{\ast\ast})e^{-(\alpha_V + \beta_V)t} < V^{\ast\ast}$ for all $t$. Since $\partial_V N_\infty < 0$ we have $N_\infty(G, V(t)) > N_\infty^{\min,\mathrm{L2}}(G)$, and therefore, at any common value of $N$,
\[
\dot N_\mathrm{actual} = \lambda_N(N_\infty(G, V(t)) - N) > \lambda_N(N_\infty^{\min,\mathrm{L2}} - N) = \dot N_\mathrm{ideal},
\]
irrespective of the sign of $N_\infty-N$. The two scalar vector fields are globally Lipschitz in $N$ and the actual one is pointwise larger, so the scalar comparison theorem gives $N_\mathrm{actual}(T) \ge N_\mathrm{ideal}(T)$ for equal values at time $t$. Hence $N_\mathrm{actual}(T) \le N_\mathrm{crit}$ forces $N_\mathrm{ideal}(T) \le N_\mathrm{crit}$, i.e.\ $N(t) \le N^\ast_t$ by the first case; contrapositively $N(t) > N^\ast_t \Rightarrow N_\mathrm{actual}(T) > N_\mathrm{crit}$. If $V$ is strictly below $V^{\ast\ast}$ on a set of positive length, variation of constants gives $N_\mathrm{actual}(T)>N_\mathrm{ideal}(T)$ and establishes the stated one-way implication.
\end{proof}

\begin{remark}[Equilibrium and transient separatrices]
The separatrix is exact when the vascular state begins at its maximum-control equilibrium $V^{\ast\ast}$. For any lower starting value, the vascular state approaches $V^{\ast\ast}$ from below over time, and the curve \eqref{eq:sepL2} provides a one-sided bound: crossing the separatrix upward implies that the threshold will be exceeded. \ADreview{At Level 3 with $\delta_N=0$ and both protective states fixed at their maximum-control equilibria, the same calculation gives \eqref{eq:sepL2} with $N_\infty(G,V^{\ast\ast},L^{\ast\ast})$ in place of $N_\infty^{\min,\mathrm{L2}}(G)$.}
\end{remark}

\begin{figure}[htbp]
\centering
\includegraphics[width=\textwidth]{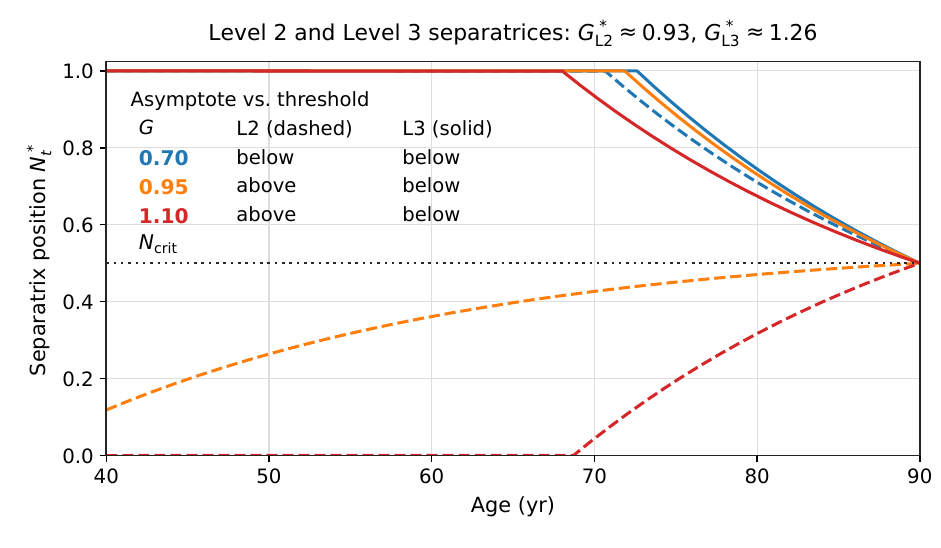}
\caption{Limiting Level 2 ($u_V \equiv 1$, dashed) and Level 3 ($u_V \equiv u_L \equiv 1$, solid) terminal-threshold boundaries at $G=0.7$, $0.95$, and $1.10$, computed with $\delta_N=0$ and protective states at their maximum-control equilibria. Horizon $T = 50$\,yr, chosen so that the \ADreview{curves remain distinguishable}; all other results use $T_\mathrm{obs} = 60$\,yr. The value $G=1.10$ lies outside the modelled parameter range $[0,1]$ and is included solely to illustrate the separation between the two critical genotypes. \ADreview{Values outside $[0,1]$ are clipped for display.}}
\label{fig:sep}
\end{figure}

\begin{figure}[htbp]
\centering
\includegraphics[width=\textwidth]{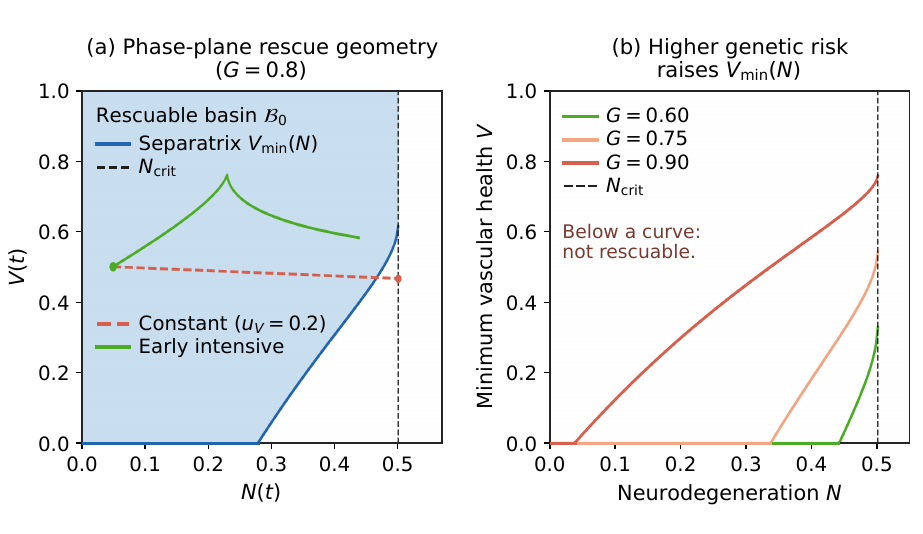}
\caption{Level 2 finite-horizon rescue geometry ($\delta_N=0$, $T=T_\mathrm{obs}=60$\,yr). (a) At $G=0.8$, the blue region shows initial states in the region above $V_{\min}(N)$ where the boundary is defined: these are states from which the trajectory does not reach the threshold over 60 years under maximum vascular control. The boundary is found by shooting with $u_V=1$ and recording which initial states satisfy $\max_{0\le s\le 60}N(s)<N_\mathrm{crit}$. The two trajectories start from the same $(N_0,V_0)=(0.05,0.50)$. The constant comparator ($u_V=0.2$) crosses the threshold at approximately $25.3$\,yr, while the early-intensive schedule ($u_V=1$ for 20\,yr, then $u_V=0.3$) does not reach the threshold over 60 years. (b) The boundary $V_{\min}(N)$ for three genetic-risk values. As $G$ increases, the curve moves upward: a higher initial vascular state is required, narrowing the feasible region.}
\label{fig:rescuable_basin}
\end{figure}

The Level 2 critical genotype is $G^\ast_{\mathrm{L2}} = (\theta_V V^{\ast\ast} - \theta_0)/\theta_G = 13/14 \approx 0.929$; this is the clearance-free ($\delta_N=0$) critical genotype at which $N_\infty = N_\mathrm{crit}$. For individuals with $G < G^\ast_{\mathrm{L2}}$, the maximum-control equilibrium $N_\infty^{\min,\mathrm{L2}}$ lies below $N_\mathrm{crit}$, so sustained maximum vascular control keeps the long-run burden below the threshold at these parameter values. The threshold structure is analogous to the basin-of-attraction boundaries studied in \ADreview{population biology} \citep{Strogatz2018,Kuznetsov2004}. Figure~\ref{fig:sep} gives the terminal-threshold boundaries under equilibrated protection across \ADreview{Levels 2 and 3}. Figure~\ref{fig:rescuable_basin} shows the Level 2 initial states in the $(N_0, V_0)$ plane that avoid a first crossing over 60 years under maximal vascular control; the boundary $V_{\min}(N)$ is upward-sloping \ADreview{where positive}, so a higher initial burden \ADreview{there} requires a correspondingly higher initial vascular state.

\subsection{Clearance perturbation estimates}

The closed-form window $W(G)$ was derived under $\delta_N = 0$. We now quantify how the actual clearance term, with strength $\varepsilon = \delta_N > 0$, perturbs both the trajectory and the first-passage time. Let $N_\varepsilon$ and $N^{(0)}$ start from the same initial value and be driven by the same $\ADreview{S(t):=N_\infty(G,V(t),L(t))}$, with clearance strengths $\varepsilon$ and $0$, respectively.

\begin{proposition}[Exact trajectory bound]
\label{prop:perturb_traj}
For every $\varepsilon\ge0$ for which both trajectories remain in $[0,1]$,
\begin{equation}
|N_\varepsilon(t)-N^{(0)}(t)|
\le \frac{M\varepsilon}{\lambda_N}(1-e^{-\lambda_Nt})
\le \frac{M\varepsilon}{\lambda_N},
\qquad M = \frac{27}{256}.
\label{eq:perturb_traj}
\end{equation}
\end{proposition}

\begin{proof}
Writing $\ADreview{D_{\varepsilon}}=N_\varepsilon-N^{(0)}$ and subtracting the two state equations gives
\[
\ADreview{\dot D_{\varepsilon}}+\lambda_N\ADreview{D_{\varepsilon}}=-\varepsilon h(N_\varepsilon),\qquad \ADreview{D_{\varepsilon}}(0)=0.
\]
This identity is exact; no power-series remainder is introduced. Multiplying by $e^{\lambda_Nt}$ and integrating from $0$ to $t$ gives
\[
\ADreview{D_{\varepsilon}}(t)=-\varepsilon e^{-\lambda_Nt}\int_0^te^{\lambda_Ns}h(N_\varepsilon(s))\,ds.
\]
On $[0,1]$, $0\le h\le M$. Therefore
\[
|\ADreview{D_{\varepsilon}}(t)|\le \varepsilon M e^{-\lambda_Nt}
\int_0^te^{\lambda_Ns}\,ds
=\frac{M\varepsilon}{\lambda_N}(1-e^{-\lambda_Nt}),
\]
which proves \eqref{eq:perturb_traj}.
\end{proof}

\begin{remark}[Uniformity in the controls]
The bound holds uniformly over all common deterministic admissible control processes. The controls enter through $\ADreview{S}(t)$ and cancel when the two state equations are subtracted, so the error is determined entirely by the clearance term.
\end{remark}

\begin{proposition}[First-order window estimate]
\label{prop:perturb_window}
Suppose $N^{(0)}$ crosses $N_\mathrm{crit}$ at $W$ and the crossing is transverse:
\[
\dot N^{(0)}(W)=\lambda_N[\ADreview{S}(W)-N_\mathrm{crit}]>0.
\]
If $W_\varepsilon$ is the nearby crossing time, then
\begin{equation}
\limsup_{\varepsilon\downarrow0}
\frac{|W_\varepsilon-W|}{\varepsilon}
\le \frac{M}{\lambda_N^2[\ADreview{S}(W)-N_\mathrm{crit}]}.
\label{eq:perturb_window}
\end{equation}
\end{proposition}

\begin{proof}
Because the vector field is smooth in $(N,\varepsilon)$, the solution is differentiable in $\varepsilon$ on every bounded interval before absorption. Put
$Q(t)=\partial_\varepsilon N_\varepsilon(t)|_{\varepsilon=0}$. Differentiating the state equation at $\varepsilon=0$ gives
\[
\dot Q+\lambda_NQ=-h(N^{(0)}),\qquad Q(0)=0.
\]
Variation of constants yields
\[
Q(t)=-e^{-\lambda_Nt}\int_0^te^{\lambda_Ns}h(N^{(0)}(s))\,ds,
\qquad |Q(t)|\le\frac{M}{\lambda_N}.
\]
Now set $F(t,\varepsilon)=N_\varepsilon(t)-N_\mathrm{crit}$. At $(W,0)$, $F=0$ and $\partial_tF=\lambda_N[\ADreview{S}(W)-N_\mathrm{crit}]>0$, so the implicit function theorem supplies a differentiable $W_\varepsilon$. Differentiating $F(W_\varepsilon,\varepsilon)=0$ gives
\[
W'_0=-\frac{Q(W)}{\lambda_N[\ADreview{S}(W)-N_\mathrm{crit}]}.
\]
Since $W_\varepsilon-W=\varepsilon W'_0+o(\varepsilon)$, the bound on $Q$ proves \eqref{eq:perturb_window}.
\end{proof}

At the baseline values $\varepsilon = 0.010$ and $\lambda_N = 0.040$, the exact trajectory bound from Proposition~\ref{prop:perturb_traj} evaluates to $0.0264$. The first-order asymptotic envelopes from \eqref{eq:perturb_window} are $1.99$\,yr at $G = 0.5$ and $1.38$\,yr at $G = 0.7$; these \ADreview{bound} the leading-order \ADreview{term} in the $\varepsilon \to 0$ expansion of $|W_\varepsilon - W|$ and do not bound the actual $\delta_N = 0.010$ perturbation uniformly.

\begin{figure}[htbp]
\centering
\includegraphics[width=\textwidth]{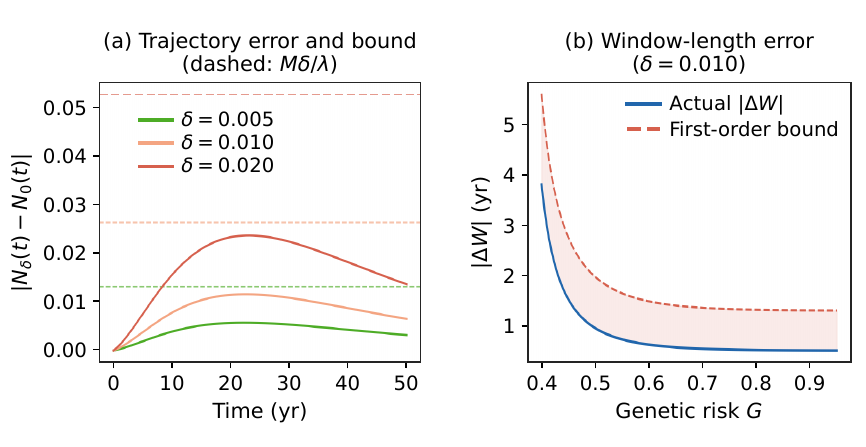}
\caption{Clearance perturbation at Level 1. (a) Trajectory error and the exact bound in \eqref{eq:perturb_traj}. (b) Numerically observed window error and the bound from \eqref{eq:perturb_window}, which shows the bound on the first-order coefficient multiplied by the plotted clearance strength $\varepsilon$.}
\label{fig:perturb}
\end{figure}

\begin{table}[htbp]
\centering
\begin{tabular}{@{}rrrr@{}}
\toprule
$G$ & $N_\infty(G)$ & $W(G)$~(yr) & first-order envelope~(yr) \\
\midrule
0.50 & 0.832 & 21.42 & 1.99 \\
0.70 & 0.979 & 16.56 & 1.38 \\
0.90 & 0.998 & 16.10 & 1.32 \\
\bottomrule
\end{tabular}
\caption{Level 1 prevention windows and the first-order clearance envelope at $V=L=0$. The sensitivity analysis in Table~\ref{tab:sens} uses $V=L=0.10$ and retains the nonlinear-clearance term, so its baseline window differs.}
\label{tab:windows}
\end{table}

\begin{figure}[htbp]
\centering
\includegraphics[width=\textwidth]{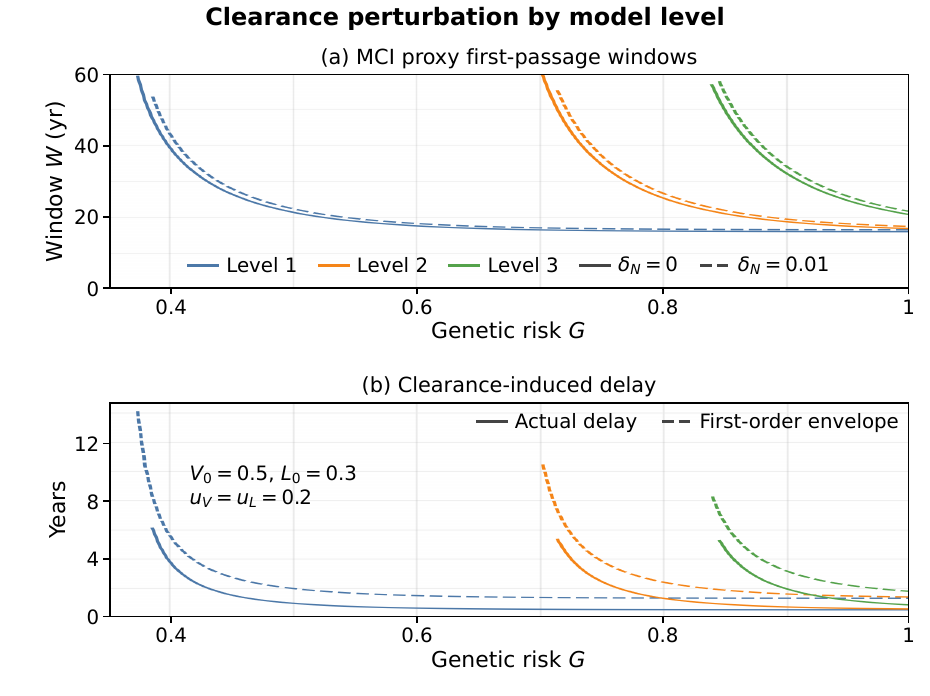}
\caption{Clearance perturbation by model level under moderate constant controls. Solid curves in panel (a) use $\delta_N=0$ and dashed curves $\delta_N=0.01$. Panel (b) compares the observed finite-$\delta_N$ delay with the first-order asymptotic envelope from Proposition~\ref{prop:perturb_window}, which bounds the leading-order term in the small-$\varepsilon$ expansion.}
\label{fig:perturb_levels}
\end{figure}

At Levels 2 and 3, $\ADreview{S}(t)$ changes with the protective states and no closed form is available, so we evaluate the perturbation numerically. Figure~\ref{fig:perturb_levels} uses $V_0 = 0.5$, $L_0 = 0.3$, and moderate constant controls $u_V = u_L = 0.2$. At $G = 0.7$, neither Level 2 nor Level 3 crosses the threshold within 60 years, so no window perturbation \ADreview{is observed}. For the finite crossings at $G = 0.9$ and $G = 1.0$, Table~\ref{tab:perturb_levels} separates the numerically observed clearance-induced delay from the first-order envelope.

\begin{table}[htbp]
\centering
\begin{tabular}{@{}rrrrr@{}}
\toprule
Level & $G$ & $W_0$ (yr) & observed delay (yr) & first-order envelope (yr) \\
\midrule
1 & 0.9 & 16.10 & 0.53 & 1.32 \\
1 & 1.0 & 16.06 & 0.53 & 1.32 \\
2 & 0.9 & 18.80 & 0.73 & 1.61 \\
2 & 1.0 & 16.92 & 0.59 & 1.41 \\
3 & 0.9 & 32.12 & 1.94 & 3.16 \\
3 & 1.0 & 20.77 & 0.86 & 1.79 \\
\bottomrule
\end{tabular}
\caption{Numerical clearance perturbation under the setup of Figure~\ref{fig:perturb_levels}. Envelopes are $\varepsilon$ times the derivative bound in Proposition~\ref{prop:perturb_window} and quantify the leading-order response.}
\label{tab:perturb_levels}
\end{table}

\subsection{Contraction under time-varying controls}

We now show that the \ADreview{non-terminal} Level 3 system is globally contracting under any shared admissible control pair. This result implies that two solutions starting from different initial states will converge toward each other over time, and it also yields the global asymptotic stability of the constant-control equilibrium as a corollary.

\begin{proposition}[Trajectory contraction]
\label{prop:contract}
\ADreview{Fix a common $G$ and assume $\delta_N\ge 0$, $\lambda_N > \delta_N/4$, $\alpha_V,\alpha_L,\kappa,\theta_V,\theta_L>0$ and $\beta_V,\beta_L\ge 0$} and set $\mu_N = \lambda_N - \delta_N/4$, $L_\infty^V = \kappa\theta_V/4$, $L_\infty^L = \kappa\theta_L/4$. For two non-terminal solutions of \eqref{eq:L3} with $N_i(0)<1$ under the same controls,
\begin{align}
|V_1(t) - V_2(t)| &\le |V_1(0) - V_2(0)|\,e^{-\alpha_V t}, \label{eq:contractV}\\
|L_1(t) - L_2(t)| &\le |L_1(0) - L_2(0)|\,e^{-\alpha_L t}, \label{eq:contractL}\\
|N_1(t) - N_2(t)| &\le |N_1(0) - N_2(0)|\,e^{-\mu_N t} + \lambda_N\!\int_0^t e^{-\mu_N(t-s)}\bigl(L_\infty^V |V_1 - V_2| + L_\infty^L |L_1 - L_2|\bigr)(s)\,ds.
\label{eq:contractN}
\end{align}
The Level 2 case drops \eqref{eq:contractL} and its term in \eqref{eq:contractN}.
\end{proposition}

\begin{proof}
For $\ADreview{\Delta^V}=V_1-V_2$, subtracting the two equations under their shared control gives
$\ADreview{\dot \Delta^V}=-(\alpha_V+\beta_Vu_V)\ADreview{\Delta^V}$. Hence
\[
\ADreview{\Delta^V}(t)=\ADreview{\Delta^V}(0)\exp\!\left[-\int_0^t(\alpha_V+\beta_Vu_V(s))\,ds\right],
\]
and $u_V\ge0$ yields \eqref{eq:contractV}. Likewise,
\[
\ADreview{\Delta^L}(t)=\ADreview{\Delta^L}(0)\exp\!\left[-\int_0^t(\alpha_L+\beta_Lu_L(s))\,ds\right],
\]
so $u_L\ge0$ yields \eqref{eq:contractL}.

For $\ADreview{\Delta^N}=N_1-N_2$, subtracting the $N$-equations gives
\[
\ADreview{\dot \Delta^N}=-\lambda_N\ADreview{\Delta^N}-\delta_N[h(N_1)-h(N_2)]
+\lambda_N[N_\infty(G,V_1,L_1)-N_\infty(G,V_2,L_2)].
\]
Telescope the last difference first in $V$ and then in $L$. Since
$|\partial_VN_\infty|\le L_\infty^V$ and $|\partial_LN_\infty|\le L_\infty^L$ by
$\sigma_\kappa'\le\kappa/4$, its absolute value is at most
$L_\infty^V|\ADreview{\Delta^V}|+L_\infty^L|\ADreview{\Delta^L}|$. The mean value theorem applied to $h$ and the bound $h'\ge-1/4$ give, after multiplying by $\operatorname{sgn}(\ADreview{\Delta^N})$ (or by regularizing $|\ADreview{\Delta^N}|$ at zero),
\[
\frac{d}{dt}|\ADreview{\Delta^N}| \le -\mu_N |\ADreview{\Delta^N}| + \lambda_N[L_\infty^V|\ADreview{\Delta^V}| + L_\infty^L|\ADreview{\Delta^L}|],
\]
for almost every $t$. Multiplication by $e^{\mu_Nt}$, integration over $[0,t]$, and division by $e^{\mu_Nt}$ yield \eqref{eq:contractN}.
\end{proof}

\begin{remark}[Constant controls]
\label{rem:gas}
For constant controls $\bar u_V$ and $\bar u_L$, the protective-state equilibria are
\[
V^\ast = \frac{\beta_V V_\mathrm{max} \bar u_V}{\alpha_V + \beta_V \bar u_V},
\qquad
L^\ast = \frac{\beta_L \bar u_L}{\alpha_L + \beta_L \bar u_L},
\]
and $N^\ast$ is the unique interior zero of $\lambda_N[N_\infty(G, V^\ast, L^\ast) - N] - \delta_N h(N)$. Proposition~\ref{prop:contract} then gives global asymptotic stability for all non-terminal initial states. The protective states converge at their own natural relaxation rates. The \ADreview{guaranteed} convergence rate for $N$ is determined by the slowest of $\mu_N$, $\alpha_V + \beta_V \bar u_V$, and $\alpha_L + \beta_L \bar u_L$, with the usual polynomial prefactor when \ADreview{a protective rate equals $\mu_N$}. The terminal state $N = 1$ remains a separate absorbing boundary.
\end{remark}

\subsection{Stochastic--zero-noise \texorpdfstring{$L^2$}{L2} comparison}

Proposition~\ref{prop:contract} controls the gap between two deterministic solutions. Here we bound the gap between a stochastic path and its zero-noise counterpart, driven by the same realized control process. The key tool is the Burkholder--Davis--Gundy inequality, which provides \ADreview{moment bounds for the pathwise supremum} of the martingale deviation. Set $\mu_V := \alpha_V$, $\mu_L := \alpha_L$, and
\begin{equation}
F_1 = \sigma_N^2,
\quad
F_2 = \sigma_N^2 + \frac{(\lambda_N L_\infty^V)^2\sigma_V^2}{2\mu_V\mu_N},
\quad
F_3 = \sigma_N^2 + \frac{(\lambda_N L_\infty^V)^2\sigma_V^2}{\mu_V\mu_N} + \frac{(\lambda_N L_\infty^L)^2\sigma_L^2}{\mu_L\mu_N}.
\label{eq:Fk}
\end{equation}

\begin{theorem}[Pre-absorption \texorpdfstring{$L^2$}{L2} comparison]
\label{thm:sde_compare}
Under the assumptions of Proposition~\ref{prop:contract} and \S\ref{ssec:sde_setup}, drive the stochastic system and its zero-noise comparison system by the same realized progressively measurable control process, and start them from the same interior state. First, the fixed-time pre-absorption second moment satisfies
\[
\sup_{0\le t\le T_\mathrm{obs}}\mathbb E[(N_t-n_t)^2\mathbf1_{\{t<\tau_1\}}]
\le
\begin{cases}
F_1/(2\mu_N),&\text{Level 1},\\
F_2/\mu_N,&\text{Level 2},\\
F_3/\mu_N,&\text{Level 3}.
\end{cases}
\]
At Levels 2--3, the corresponding fixed-time supremum over $[0,T_\mathrm{obs}]$ for $V$ is at most $\sigma_V^2/(2\mu_V)$; at Level 3 the bound for $L$ is $\sigma_L^2/(2\mu_L)$. Second, for each fixed $T\le T_\mathrm{obs}$ and each level $k$, there is a finite $\widehat C_k(T)=O(\sigma^2)$ such that the expected pathwise maximum satisfies
\begin{equation}
\mathbb E\!\left[\sup_{0\le s\le T\wedge\tau_1}|N_s-n_s|^2\right]\le\widehat C_k(T),
\qquad \sigma:=\max(\sigma_N,\sigma_V,\sigma_L).
\label{eq:maximal_preabs}
\end{equation}
\end{theorem}

\begin{proof}
\ADreview{For each realization of the control process}, each zero-noise comparison path has finite variation and remains in the interior by the boundary signs of its drift. For $V$ and $L$, a lower reflection occurs with $D_t^X=X_t-x_t<0$, while an upper reflection occurs with $D_t^X>0$ and enters with a minus sign; both local-time contributions to $d(D_t^X)^2$ are therefore non-positive. For $N$ there is only lower reflection before $\tau_1$, and at $N_t=0$ its contribution is
$2D_t^N d\ell_t^{0,N}=-2n_t d\ell_t^{0,N}\le0$. Define the indicator-weighted squared error
\[
Z_t^N:=(D_t^N)^2\mathbf 1_{\{t<\tau_1\}},
\qquad D_t^N:=N_t-n_t.
\]
At $\tau_1$, the indicator changes from one to zero. In the product rule for $Z^N$, this change contributes the finite-variation term $-(D_{\tau_1-}^N)^2\le0$. It can therefore be omitted when deriving an upper bound. This restriction is necessary because after absorption the stochastic state is fixed at $N=1$, whereas the zero-noise comparison path remains in the interior.

\emph{Level 1.} Let $b(x)=\lambda_N(N_\infty-x)-\delta_Nh(x)$. Proposition~\ref{prop:l1stab} and the mean value theorem give
$D_t^N[b(N_t)-b(n_t)]\le-\mu_N(D_t^N)^2$ before absorption. It\^o's formula, together with the two non-positive terms just identified, yields
\[
dZ_t^N\le\mathbf 1_{\{t<\tau_1\}}
\bigl[-2\mu_N(D_t^N)^2+\sigma_N^2\bigr]dt+d\ADreview{M^{\mathrm{fix}}}_t,
\]
where
\[
\ADreview{M^{\mathrm{fix}}}_t=2\sigma_N\int_0^t\mathbf1_{\{s<\tau_1\}}D_s^N\,dW_s^N.
\]
Because $|D_s^N|\le1$ before absorption, $\ADreview{M^{\mathrm{fix}}}$ is square-integrable on every bounded horizon and $\mathbb E[\ADreview{M^{\mathrm{fix}}}_t]=0$. Thus no maximal martingale estimate is needed for this fixed-time calculation. \ADreview{Expectations are unconditional. We interpret differential inequalities for expectations in the sense of measures. Equivalently, one can apply the integrating factor before taking expectations and then drop the non-positive reflection and absorption terms.} With $z(t)=\mathbb E[Z_t^N]$,
\[
z'(t)\le-2\mu_Nz(t)+\sigma_N^2\mathbb P(t<\tau_1)
\le-2\mu_Nz(t)+\sigma_N^2.
\]
Multiplying by $e^{2\mu_Nt}$ gives
$(e^{2\mu_Nt}z(t))'\le\sigma_N^2e^{2\mu_Nt}$. Since $z(0)=0$,
\[
z(t)\le e^{-2\mu_Nt}\int_0^t\sigma_N^2e^{2\mu_Ns}\,ds
=\frac{\sigma_N^2}{2\mu_N}(1-e^{-2\mu_Nt})
\le\frac{F_1}{2\mu_N}.
\]

Before treating Levels 2--3, we derive the protective-state estimates. For $X\in\{V,L\}$, write $\ADreview{\gamma_X}(t)=\alpha_X+\beta_Xu_X(t)\ge\mu_X$. The difference between the stochastic and zero-noise equations is
\[
dD_t^X=-\ADreview{\gamma_X}(t)D_t^X\,dt+\sigma_X\,dW_t^X
+d\ell_t^{0,X}-d\ell_t^{b_X,X},
\]
where $b_V=V_\mathrm{max}$ and $b_L=1$; the deterministic regulators vanish because the comparison trajectory remains in the interior. It\^o's formula and the boundary signs described above give
\[
d(D_t^X)^2
\le\bigl[-2\mu_X(D_t^X)^2+\sigma_X^2\bigr]dt
+2\sigma_XD_t^X\,dW_t^X.
\]
Taking expectations removes the martingale term. With
$y_X(t)=\mathbb E[(D_t^X)^2]$ and $y_X(0)=0$,
\[
y_X'(t)\le-2\mu_Xy_X(t)+\sigma_X^2.
\]
Multiplying by $e^{2\mu_Xt}$ and integrating gives
\[
y_X(t)\le e^{-2\mu_Xt}\int_0^te^{2\mu_Xs}\sigma_X^2\,ds
=\frac{\sigma_X^2}{2\mu_X}(1-e^{-2\mu_Xt})
\le\frac{\sigma_X^2}{2\mu_X}.
\]

\emph{Level 2.} For $Z^N$, Lipschitz continuity of $N_\infty$ in $V$ gives
\[
z'(t)\le-2\mu_Nz(t)
+2\lambda_NL_\infty^V
\mathbb E[\mathbf 1_{\{t<\tau_1\}}|D_t^N||D_t^V|]+\sigma_N^2.
\]
Apply $2xy\le \ADreview{\nu} x^2+y^2/\ADreview{\nu}$ with $x=|D^N|$, $y=\lambda_NL_\infty^V|D^V|$, and $\ADreview{\nu}=\mu_N$:
\[
2\lambda_NL_\infty^V|D^N||D^V|
\le\mu_N(D^N)^2+\frac{(\lambda_NL_\infty^V)^2}{\mu_N}(D^V)^2.
\]
Taking expectations and using $\mathbb E[(D_t^V)^2]\le\sigma_V^2/(2\mu_V)$ gives
\[
z'(t)\le-\mu_Nz(t)+\sigma_N^2
+\frac{(\lambda_NL_\infty^V)^2\sigma_V^2}{2\mu_V\mu_N}
=-\mu_Nz(t)+F_2.
\]
Multiplication by $e^{\mu_Nt}$ gives
$(e^{\mu_Nt}z(t))'\le F_2e^{\mu_Nt}$. Since $z(0)=0$,
\[
z(t)\le e^{-\mu_Nt}\int_0^tF_2e^{\mu_Ns}\,ds
=\frac{F_2}{\mu_N}(1-e^{-\mu_Nt})
\le\frac{F_2}{\mu_N}.
\]

\emph{Level 3.} The protective-state calculation above gives
$\mathbb E[(D_t^L)^2]\le\sigma_L^2/(2\mu_L)$. Put $a_V=\lambda_NL_\infty^V$ and $a_L=\lambda_NL_\infty^L$. Before applying Young's inequality, the $N$-estimate is
\[
z'(t)\le-2\mu_Nz(t)+\sigma_N^2
+2\sum_{X\in\{V,L\}}a_X
\mathbb E[\mathbf1_{\{t<\tau_1\}}|D_t^N||D_t^X|].
\]
For each $X\in\{V,L\}$, apply $2xy\le\ADreview{\nu} x^2+y^2/\ADreview{\nu}$ with $x=|D^N|$, $y=a_X|D^X|$, and $\ADreview{\nu}=\mu_N/2$:
\[
2a_X|D^N||D^X|
\le\frac{\mu_N}{2}(D^N)^2
+\frac{2a_X^2}{\mu_N}(D^X)^2.
\]
The two $(D^N)^2$ terms sum to $\mu_N(D^N)^2$; combined with the original coefficient $-2\mu_N$, the remaining coefficient is $-\mu_N$. The remaining terms satisfy
\begin{align*}
z'(t)
&\le-\mu_Nz(t)+\sigma_N^2
+\frac{2a_V^2}{\mu_N}\frac{\sigma_V^2}{2\mu_V}
+\frac{2a_L^2}{\mu_N}\frac{\sigma_L^2}{2\mu_L}\\
&=-\mu_Nz(t)+F_3.
\end{align*}
Solving this scalar differential inequality as above yields
\[
z(t)\le e^{-\mu_Nt}\int_0^tF_3e^{\mu_Ns}\,ds
=\frac{F_3}{\mu_N}(1-e^{-\mu_Nt})
\le\frac{F_3}{\mu_N}.
\]

We now prove the maximal estimate directly for the neurodegeneration coordinate. Fix $T\le T_\mathrm{obs}$, set $\rho:=T\wedge\tau_1$, and define
\begin{equation}
\Psi_k(t):=
\mathbb E\!\left[
\sup_{0\le s\le t}|D_{s\wedge\rho}^N|^2
\right],
\qquad 0\le t\le T.
\label{eq:Psi_definition}
\end{equation}
At $t=T$, the left-hand side is exactly the quantity in \eqref{eq:maximal_preabs}. The stopped martingale appearing in the $N$-equation is
\begin{equation}
M_s^N:=2\sigma_N\int_0^{s\wedge\rho}D_r^N\,dW_r^N.
\label{eq:N_maximal_martingale}
\end{equation}
As above, the lower-reflection contribution is non-positive and can be omitted from an upper bound.

At Level 1, define the scalar drift
\[
b_1(x):=\lambda_N\bigl[N_\infty(G)-x\bigr]-\delta_N h(x).
\]
For $N_t,n_t\in[0,1]$, the mean value theorem gives a point $\xi_t$
between $N_t$ and $n_t$ such that
\[
b_1(N_t)-b_1(n_t)=b_1'(\xi_t)D_t^N.
\]
Since $h'(x)\ge-1/4$ on $[0,1]$,
\[
b_1'(x)=-\lambda_N-\delta_N h'(x)
\le-\lambda_N+\frac{\delta_N}{4}
=-\mu_N,
\qquad x\in[0,1].
\]
Consequently, the drift difference satisfies the explicit dissipativity estimate
\[
2D_t^N\bigl[b_1(N_t)-b_1(n_t)\bigr]
=2b_1'(\xi_t)(D_t^N)^2
\le-2\mu_N(D_t^N)^2.
\]
Applying It\^o's formula up to $s\wedge\rho$ and omitting the
non-positive lower-reflection contribution therefore gives, for $0\le s\le t$,
\[
|D_{s\wedge\rho}^N|^2
\le-2\mu_N\int_0^{s\wedge\rho}|D_r^N|^2\,dr
   +\sigma_N^2(s\wedge\rho)+M_s^N
\le\sigma_N^2(s\wedge\rho)+M_s^N.
\]
Taking the supremum and then expectation therefore yields
\[
\Psi_1(t)
\le F_1t+
\mathbb E\!\left[\sup_{0\le s\le t}|M_s^N|\right],
\qquad F_1=\sigma_N^2.
\]

For Level 2, put $a_V:=\lambda_NL_\infty^V$. Before absorption, It\^o's formula and the one-sided contraction in $N$ give
\[
d(D_t^N)^2
\le\left[-2\mu_N(D_t^N)^2
+2a_V|D_t^N||D_t^V|+\sigma_N^2\right]dt+dM_t^N.
\]
Apply Young's inequality with budget $\mu_N$:
\[
2a_V|D^N||D^V|
\le\mu_N(D^N)^2+\frac{a_V^2}{\mu_N}(D^V)^2.
\]
The remaining term $-\mu_N(D^N)^2$ is non-positive and may be discarded. Integrating up to $s\wedge\rho$, taking the supremum over $0\le s\le t$, and then taking expectations gives
\begin{align*}
\Psi_2(t)
&\le\sigma_N^2t
+\frac{a_V^2}{\mu_N}
\int_0^t\mathbb E\!\left[
\mathbf1_{\{r<\tau_1\}}(D_r^V)^2
\right]dr
+\mathbb E\!\left[\sup_{0\le s\le t}|M_s^N|\right]\\
&\le\left(
\sigma_N^2+
\frac{a_V^2\sigma_V^2}{2\mu_V\mu_N}
\right)t
+\mathbb E\!\left[\sup_{0\le s\le t}|M_s^N|\right]\\
&=F_2t+
\mathbb E\!\left[\sup_{0\le s\le t}|M_s^N|\right].
\end{align*}
The second inequality uses the fixed-time estimate
$\mathbb E[(D_r^V)^2]\le\sigma_V^2/(2\mu_V)$ proved above.

For Level 3, also put $a_L:=\lambda_NL_\infty^L$. The two coupling terms satisfy
\[
2a_V|D^N||D^V|
\le\frac{\mu_N}{2}(D^N)^2
+\frac{2a_V^2}{\mu_N}(D^V)^2,
\]
\[
2a_L|D^N||D^L|
\le\frac{\mu_N}{2}(D^N)^2
+\frac{2a_L^2}{\mu_N}(D^L)^2.
\]
Together these terms use a total Young budget of $\mu_N(D^N)^2$, leaving the non-positive drift $-\mu_N(D^N)^2$. Applying the fixed-time bounds for both protective coordinates yields
\[
\Psi_3(t)
\le F_3t+
\mathbb E\!\left[\sup_{0\le s\le t}|M_s^N|\right].
\]
Thus all three levels satisfy the single inequality
\begin{equation}
\Psi_k(t)
\le F_kt+
\mathbb E\!\left[\sup_{0\le s\le t}|M_s^N|\right].
\label{eq:Psi_before_bdg}
\end{equation}

Only the martingale term in \eqref{eq:Psi_before_bdg} requires a maximal-martingale estimate. Its quadratic variation is
\[
\langle M^N\rangle_t
=4\sigma_N^2\int_0^{t\wedge\rho}(D_r^N)^2\,dr.
\]
Let $C_\mathrm{BDG}$ denote the universal constant in the
Burkholder--Davis--Gundy (BDG) Inequality for continuous martingales. The BDG
Inequality first gives
\[
\mathbb E\!\left[\sup_{0\le s\le t}|M_s^N|\right]
\le C_\mathrm{BDG}\,
\mathbb E\!\left[\langle M^N\rangle_t^{1/2}\right].
\]
Substituting the displayed quadratic variation and using
\[
\int_0^{t\wedge\rho}(D_r^N)^2\,dr
\le t\sup_{0\le s\le t}|D_{s\wedge\rho}^N|^2,
\]
we obtain
\begin{equation}
\begin{aligned}
\mathbb E\!\left[\sup_{0\le s\le t}|M_s^N|\right]
&\le 2C_\mathrm{BDG}\sigma_N
\mathbb E\!\left[
\left(\int_0^{t\wedge\rho}(D_r^N)^2\,dr\right)^{1/2}
\right]\\
&\le 2C_\mathrm{BDG}\sigma_N\sqrt{t}\,
\mathbb E\!\left[
\left(\sup_{0\le s\le t}|D_{s\wedge\rho}^N|^2\right)^{1/2}
\right]\\
&\le 2C_\mathrm{BDG}\sigma_N\sqrt{t}\,
\left(
\mathbb E\!\left[\sup_{0\le s\le t}|D_{s\wedge\rho}^N|^2\right]
\right)^{1/2}\\
&=2C_\mathrm{BDG}\sigma_N\sqrt{t}\,\Psi_k(t)^{1/2}.
\end{aligned}
\label{eq:Psi_bdg}
\end{equation}
The third line of \eqref{eq:Psi_bdg} follows from Cauchy--Schwarz in the form
$\mathbb E[X^{1/2}]\le(\mathbb E[X])^{1/2}$ for $X\ge0$, and the last equality
is the definition \eqref{eq:Psi_definition} of $\Psi_k(t)$. Applying Young's
inequality to the last product in \eqref{eq:Psi_bdg} gives
\begin{equation}
2C_\mathrm{BDG}\sigma_N\sqrt{t}\,\Psi_k(t)^{1/2}
\le\frac12\Psi_k(t)
+2C_\mathrm{BDG}^2\sigma_N^2t.
\label{eq:Psi_young}
\end{equation}
Substitution of \eqref{eq:Psi_young} into \eqref{eq:Psi_before_bdg}, followed by moving $\frac12\Psi_k(t)$ to the left, yields
\begin{equation}
\Psi_k(t)
\le2t\left(F_k+2C_\mathrm{BDG}^2\sigma_N^2\right).
\label{eq:Psi_final}
\end{equation}
In particular,
\[
\mathbb E\!\left[
\sup_{0\le s\le T\wedge\tau_1}|N_s-n_s|^2
\right]
\le2T\left(F_k+2C_\mathrm{BDG}^2\sigma_N^2\right).
\]
Thus one may take
$\widehat C_k(T)=2T(F_k+2C_\mathrm{BDG}^2\sigma_N^2)$. Since $F_k=O(\sigma^2)$, this bound is $O(\sigma^2)$ and is uniform over the common realized admissible controls.
\end{proof}

\begin{remark}[Interpretation of the stochastic bounds]
The two parts of Theorem~\ref{thm:sde_compare} bound different quantities. The fixed-time part controls
\[
\sup_{0 \le t \le T_\mathrm{obs}} \mathbb{E}\bigl[(N_t - n_t)^2 \mathbf{1}_{\{t < \tau_1\}}\bigr].
\]
For each fixed $t$ the stopped stochastic integral has mean zero, so taking expectations in It\^o's formula preserves the dissipative rate and yields the explicit time-uniform constants $F_1/(2\mu_N)$, $F_2/\mu_N$, and $F_3/\mu_N$.

The maximal bound \eqref{eq:maximal_preabs} instead takes the pathwise supremum first and then expectation. Its martingale term is handled by the BDG inequality, and Young's inequality absorbs the coupling between $N$ and the protective states. Because the protective subsystem is feed-forward and its fixed-time second moments are already in hand, the proof closes through \eqref{eq:Psi_final} without a Gr\"onwall factor. The bounds hold uniformly over all common deterministic admissible controls applied identically to both the stochastic and deterministic systems.
\end{remark}

\begin{corollary}[First-passage stability]
\label{cor:tau_stab}
Fix a deterministic admissible control schedule and use it for both paths. Fix $\eta > 0$ and let $\widehat C_k:=\widehat C_k(T_\mathrm{obs})=O(\sigma^2)$ be the Level-$k$ maximal pre-absorption bound from \eqref{eq:maximal_preabs}. Assume $N_0<N_\mathrm{crit}$, that the zero-noise path crosses at $W\in(0,T_\mathrm{obs})$, and the following uniform positive-slope and terminal-separation conditions hold:
\[
\dot n(t) \ge m > 0 \quad\text{on } [0, (W+\eta)\wedge T_\mathrm{obs}],
\qquad\text{and}\qquad
n(T_\mathrm{obs}) - N_\mathrm{crit} =: \Delta > 0 .
\]
Then
\[
\mathbb{P}\bigl(|\tau - W| > \eta\bigr) \;\le\; \widehat C_k\left(\frac{1}{\Delta^2} + \frac{2}{m^2\eta^2}\right) \;\xrightarrow{\;\sigma \to 0\;}\; 0 .
\]
\end{corollary}

\begin{proof}
Set
\[
E_k:=\sup_{0\le s\le T_\mathrm{obs}\wedge\tau_1}|N_s-n_s|.
\]
The maximal part of Theorem~\ref{thm:sde_compare} gives $\mathbb E[E_k^2]\le\widehat C_k$. Path continuity and $N_\mathrm{crit}<1$ imply that a path must cross $N_\mathrm{crit}$ strictly before it can be absorbed at $1$.

\emph{Step 1 (no crossing).} On $\{\tau>T_\mathrm{obs}\}$ the path cannot have reached $N=1$ by $T_\mathrm{obs}$, because that would already imply a threshold crossing. Thus $T_\mathrm{obs}<\tau_1$, while
$N_{T_\mathrm{obs}}<N_\mathrm{crit}$ and
$n(T_\mathrm{obs})=N_\mathrm{crit}+\Delta$. Hence this event is contained in $\{E_k>\Delta\}$.

\emph{Step 2 (late crossing).} If $W+\eta\le T_\mathrm{obs}$, then on
$\{W+\eta<\tau\le T_\mathrm{obs}\}$ neither threshold crossing nor absorption has occurred by $W+\eta$. Therefore
$N_{W+\eta}<N_\mathrm{crit}$. On the other hand,
\[
n(W+\eta)-n(W)=\int_W^{W+\eta}\dot n(s)\,ds\ge m\eta.
\]
Since $n(W)=N_\mathrm{crit}$, this gives
$n(W+\eta)\ge N_\mathrm{crit}+m\eta$. The event is therefore contained in $\{E_k>m\eta\}$. If $W+\eta>T_\mathrm{obs}$, the late event is already contained in Step~1.

\emph{Step 3 (early crossing).} On $\{\tau<W-\eta\}$, continuity gives
$N_\tau=N_\mathrm{crit}$ and $\tau<\tau_1$. Moreover,
\[
n(W)-n(\tau)=\int_\tau^W\dot n(s)\,ds
\ge m(W-\tau)>m\eta.
\]
Thus $n(\tau)<N_\mathrm{crit}-m\eta$, so
$|N_\tau-n(\tau)|>m\eta$ and the event is contained in $\{E_k>m\eta\}$.

Markov's inequality gives
$\mathbb P(E_k>\Delta)\le\widehat C_k/\Delta^2$ and
$\mathbb P(E_k>m\eta)\le\widehat C_k/(m^2\eta^2)$. A union bound over the no-crossing, late, and early events yields the displayed estimate, which tends to zero because $\widehat C_k=O(\sigma^2)$.
\end{proof}

\begin{figure}[htbp]
\centering
\includegraphics[width=\textwidth]{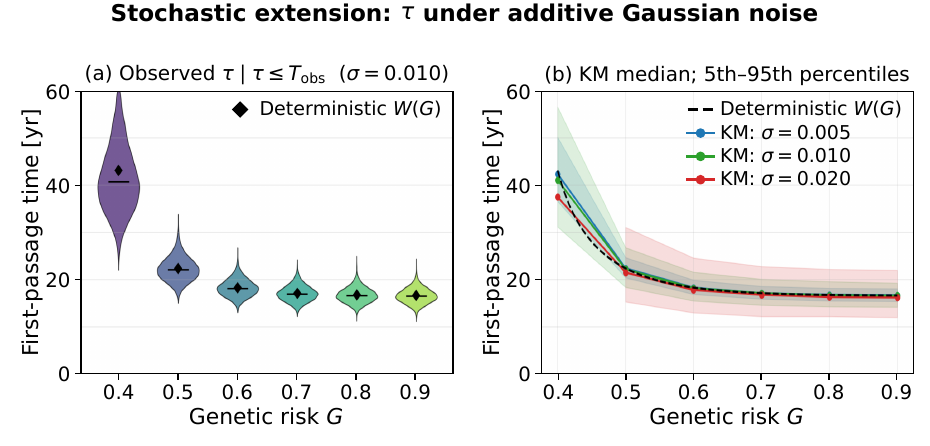}
\caption{Level 1 stochastic experiment. (a) Conditional distribution of observed $\tau$ at $\sigma_N=0.010$. (b) Kaplan--Meier median and 5th--95th percentiles at three noise levels. At $G=0.4$ and $\sigma_N=0.020$, 7\% of paths are still uncrossed at 60\,yr, so the 95th percentile is not estimable within the observation horizon and that upper end is omitted.}
\label{fig:stoch}
\end{figure}

At the baseline noise levels $\sigma_N = \sigma_V = \sigma_L = 0.010$, the square roots of the fixed-time pre-absorption second-moment upper bounds from Theorem~\ref{thm:sde_compare} are $0.037$ at Level 1, $0.119$ at Level 2, and $0.175$ at Level 3. These are $L^2$ bounds at each fixed time before absorption; the BDG-based bound additionally controls the expected squared pathwise maximum deviation before absorption at order $O(\sigma^2)$, equivalently the root-mean-square pathwise maximum deviation at order $O(\sigma)$, as stated in the maximal part of the theorem. Table~\ref{tab:sde} and Figure~\ref{fig:stoch} report a Monte Carlo evaluation for Level 1. Across the parameter combinations considered, the fraction of paths absorbed at $N = 1$ before the observation horizon ranges from zero to $20.2\%$, depending on the values of $G$ and $\sigma_N$.

\begin{table}[htbp]
\centering
\small
\begin{tabular}{@{}rrrrrrrr@{}}
\toprule
$G$ & $\sigma_N$ & median $\tau$ (yr) & IQR (yr) & $q_{25}$ & $q_{75}$ & censored & absorbed \\
\midrule
0.4 & 0.005 & 42.40 &  5.61 & 39.78 & 45.39 & 0.0009 & 0.0000 \\
0.4 & 0.010 & 40.77 &  9.57 & 36.42 & 45.99 & 0.0270 & 0.0000 \\
0.4 & 0.020 & 36.47 & 13.92 & 30.14 & 44.06 & 0.0700 & 0.0000 \\
0.5 & 0.010 & 22.13 &  3.40 & 20.49 & 23.89 & 0.0000 & 0.0000 \\
0.6 & 0.010 & 18.17 &  2.47 & 16.98 & 19.45 & 0.0000 & 0.0001 \\
0.7 & 0.010 & 17.02 &  2.24 & 15.93 & 18.17 & 0.0000 & 0.0023 \\
0.8 & 0.010 & 16.65 &  2.13 & 15.63 & 17.76 & 0.0000 & 0.0078 \\
0.9 & 0.005 & 16.63 &  1.07 & 16.11 & 17.18 & 0.0000 & 0.0000 \\
0.9 & 0.010 & 16.53 &  2.11 & 15.52 & 17.63 & 0.0000 & 0.0100 \\
0.9 & 0.020 & 16.15 &  4.00 & 14.28 & 18.28 & 0.0000 & 0.2016 \\
\bottomrule
\end{tabular}
\caption{Level 1 first-passage statistics from $10{,}000$ projected Euler--Maruyama paths per row over 60\,yr, with reflection at $N=0$ and absorption at $N=1$. Quantiles are calculated among paths that reach $N_\mathrm{crit}$ within 60 years, including paths that are subsequently absorbed at $N=1$. The fraction of paths that did not reach $N_\mathrm{crit}$ within the horizon (censored) and the fraction absorbed at $N=1$ by 60 years are reported separately.}
\label{tab:sde}
\end{table}

\subsection{Level 3 steady-state threshold coverage}

\ADreview{The calculation following} Theorem~\ref{thm:sep2} showed that the Level 2 maximum-control equilibrium lies below $N_\mathrm{crit}$ for all $G < G^\ast_{\mathrm{L2}} = 13/14 \approx 0.929$; this is the clearance-free ($\delta_N = 0$) critical genotype at which $N_\infty = N_\mathrm{crit}$, as listed in Table~\ref{tab:L2L3}. We now show that adding lifestyle control at Level 3 shifts the equilibrium below $N_\mathrm{crit}$ for every $G \in [0, 1]$.

\begin{theorem}[{Equilibrium threshold condition at Level 3}]
\label{thm:l3rescue}
At baseline, maximum control $u_V\equiv u_L\equiv1$ gives $V^{\ast\ast}=0.8$, $L^{\ast\ast}=8/13$, and
\[
G^\ast_{\mathrm{L3}} = \frac{\theta_V V^{\ast\ast} + \theta_L L^{\ast\ast} - \theta_0}{\theta_G} = \frac{1.6 + 12/13 + 1}{2.8} \approx \ADreview{1.258.}
\]
Because $G^\ast_{\mathrm{L3}}>1$, it follows that $N_\infty^{\min,\mathrm{L3}}(G)<N_\mathrm{crit}$ for every $G\in[0,1]$.
\end{theorem}

\begin{proof}
With $u_V=u_L=1$, the protective-state equilibria solve
\[
0=\beta_VV_\mathrm{max}-(\alpha_V+\beta_V)V,
\qquad
0=\beta_L-(\alpha_L+\beta_L)L.
\]
Thus $V^{\ast\ast}=0.08/0.10=0.8$ and $L^{\ast\ast}=0.08/0.13=8/13$. Because
$\sigma_\kappa(z)=1/2$ if and only if $z=0$, the threshold equation
$N_\infty(G^\ast_{\mathrm{L3}},V^{\ast\ast},L^{\ast\ast})=N_\mathrm{crit}=1/2$ is equivalent to
\[
\theta_0+\theta_GG^\ast_{\mathrm{L3}}-\theta_VV^{\ast\ast}-\theta_LL^{\ast\ast}=0.
\]
Solving gives the displayed value $G^\ast_{\mathrm{L3}}\approx1.258>1$. Finally,
$\partial_GN_\infty=\kappa\theta_GN_\infty(1-N_\infty)>0$, so the \ADreview{maximum-control sigmoid target} is strictly increasing in $G$. It is below $N_\mathrm{crit}$ precisely for $G<G^\ast_{\mathrm{L3}}$, which includes all of $[0,1]$.
\end{proof}

\begin{remark}[Equilibrium versus finite-horizon behavior]
Theorem~\ref{thm:l3rescue} characterizes the asymptotic equilibria $V^{\ast\ast}$ and $L^{\ast\ast}$ under maximum control. Finite-horizon behavior also depends on the transients from the initial state $(V_0, L_0)$ and on the current burden level $N$. The theorem establishes that the long-run equilibrium destination lies below the threshold at the stated parameter values, but reaching that destination takes time and threshold crossing may still occur over a finite horizon.
\end{remark}

Table~\ref{tab:L2L3} contrasts the Level 2 and Level 3 steady-state limits. Adding lifestyle control shifts the sigmoid argument by $-\theta_L L^{\ast\ast} \approx -0.923$ and raises the critical genotype from $G^\ast_{\mathrm{L2}} = 13/14 \approx 0.929$ to $G^\ast_{\mathrm{L3}} \approx 1.258$. For an individual at $G = 1.0$, the \ADreview{maximum-intervention sigmoid target} falls from $0.690$ at Level 2 to $0.053$ at Level 3, a reduction of $0.637$ in absolute terms, or approximately $92\%$ relative to the Level 2 value.

\begin{table}[htbp]
\centering
\begin{tabular}{@{}lrr@{}}
\toprule
Quantity & Level 2 & Level 3 \\
\midrule
$V^{\ast\ast}$ & 0.8000 & 0.8000 \\
$L^{\ast\ast}$ & not included & 0.6154 \\
Sigmoid argument intercept under maximal control & $-2.60$ & $-3.5231$ \\
Critical genotype $G^\ast$ & $13/14 \approx 0.9286$ & $\approx 1.2582$ \\
Range with $N_\infty^{\min}(G)<N_\mathrm{crit}$ & $[0, \ADreview{13/14})$ & $[0, 1]$ \\
$N_\infty^{\min}(G = 1.0)$ & 0.690 & 0.053 \\
\bottomrule
\end{tabular}
\caption{Level 2 (maximum $u_V$) vs Level 3 (maximum $u_V, u_L$). The sigmoid argument intercept under maximal control is $\theta_0-\theta_VV^{\ast\ast}-\theta_LL^{\ast\ast}$ (with $L^{\ast\ast}=0$ at Level 2). Critical genotype $G^\ast$ is the value at which $N_\infty^{\min} = N_\mathrm{crit}$ under maximum control; this is an equilibrium condition \ADreview{in} the clearance-free \ADreview{case}. The full-model critical values (with $\delta_N = 0.01$) are $0.93415$ at Level 2 and $1.26382$ at Level 3.}
\label{tab:L2L3}
\end{table}

\FloatBarrier
\subsection{Optimal time-varying intervention}

We now turn to the question of how controls should be scheduled over time, rather than held constant, to minimise cumulative neurodegeneration \ADreview{plus the effort penalty}. The following theorem characterises \ADreview{necessary conditions} that an optimal pair must satisfy. The proof applies Pontryagin's minimum principle and exploits strict convexity of the Hamiltonian in the controls to obtain a unique pointwise minimiser.

\begin{theorem}[First-order necessary conditions]
\label{thm:pmp}
Let $(u_V^\ast,u_L^\ast)$ be optimal for \eqref{eq:OCP}, with \ADreview{$N_0<1$ and} corresponding state $(\ADreview{L^{\mathrm{opt}}},\ADreview{V^{\mathrm{opt}}},\ADreview{N^{\mathrm{opt}}})$. Then there exists an absolutely continuous co-state $(p_L,p_V,p_N)$ satisfying
\begin{align}
\dot p_L &= p_L(\alpha_L + \beta_L u_L^\ast) + p_N\lambda_N\kappa N_\infty(1-N_\infty)\theta_L,\label{eq:colL}\\
\dot p_V &= p_V(\alpha_V + \beta_V u_V^\ast) + p_N\lambda_N\kappa N_\infty(1-N_\infty)\theta_V,\label{eq:colV}\\
\dot p_N &= -1 + p_N\!\left[\lambda_N + \delta_N\bigl((1-N)^3-3N(1-N)^2\bigr)\right],\label{eq:colN}
\end{align}
together with the terminal conditions $p_L(T)=p_V(T)=p_N(T)=0$ and the pointwise control laws \ADreview{almost everywhere}
\[
u_V^\ast = \mathrm{clip}\!\left(\frac{-p_V\beta_V(V_\mathrm{max} - \ADreview{V^{\mathrm{opt}}})}{2\alpha_u}, 0, 1\right),
\quad
u_L^\ast = \mathrm{clip}\!\left(\frac{-p_L\beta_L(1 - \ADreview{L^{\mathrm{opt}}})}{2\alpha_u}, 0, 1\right).
\]
\end{theorem}

\begin{proof}
The running cost is continuous, the dynamics are continuously differentiable in state and control, and the admissible set $[0,1]^2$ is compact and convex, so Pontryagin's minimum principle applies \citep{Liberzon2011}. There is no terminal cost and the terminal state is free; hence $p(T)=0$. The extremal is normal: if the running-cost multiplier were zero, the adjoint equation would be homogeneous, and $p(T)=0$ would force $p\equiv0$, contradicting the non-triviality condition. We may therefore normalise the multiplier to one.

For the co-state equations, use
\[
\partial_XN_\infty=-\kappa\theta_XN_\infty(1-N_\infty),\quad X\in\{V,L\},
\qquad h'(N)=(1-N)^3-3N(1-N)^2.
\]
In particular,
$\partial_L\mathcal H=-p_L(\alpha_L+\beta_Lu_L^\ast)-p_N\lambda_N\kappa\theta_LN_\infty(1-N_\infty)$, so $\dot p_L=-\partial_L\mathcal H$ gives \eqref{eq:colL}. Similarly,
$\partial_V\mathcal H=-p_V(\alpha_V+\beta_Vu_V^\ast)-p_N\lambda_N\kappa\theta_VN_\infty(1-N_\infty)$, which gives \eqref{eq:colV}. Also
$\partial_N\mathcal H=1-p_N[\lambda_N+\delta_Nh'(N)]$, which gives \eqref{eq:colN}.

Finally, the control-dependent parts of the Hamiltonian are separate strictly convex quadratics. The first-order conditions are
\[
2\alpha_uu_V+p_V\beta_V(V_\mathrm{max}-V)=0,
\qquad
2\alpha_uu_L+p_L\beta_L(1-L)=0.
\]
Since both second derivatives equal $2\alpha_u>0$, these equations give the unique unconstrained minimisers; projecting them onto $[0,1]$ gives the stated controls.
\end{proof}

\begin{remark}[Control characterisation]
Theorem~\ref{thm:pmp} provides necessary conditions for optimality. Because the problem is non-convex in the states, these conditions do not guarantee global optimality of the computed extremal. The projected control law is unique pointwise for each fixed state and co-state. The collocation residuals confirm the boundary value problem was solved to the required tolerance; the constant-control benchmarks provide a numerical reference for the computed extremal.
\end{remark}

\begin{corollary}[Co-state signs]
\label{cor:cosign}
Assume $\lambda_N,\kappa,\theta_V,\theta_L>0$. Along any optimal trajectory, $p_N(t)>0$ and $p_V(t),p_L(t)<0$ for $t<T$; all three co-states vanish at $T$.
\end{corollary}

\begin{proof}
Equation \eqref{eq:colN} reads $\dot p_N-r(t)p_N=-1$, where
$r(t)=\lambda_N+\delta_Nh'(N(t))\ADreview{\ge\mu_N}$. Let
$I(t)=\exp[-\int_0^tr(s)\,ds]$. Then $(Ip_N)'=-I$, and integration from $t$ to $T$, using $p_N(T)=0$, gives
\[
p_N(t)=I(t)^{-1}\int_t^T I(s)\,ds>0\qquad(t<T).
\]

Next write \eqref{eq:colV} as $\dot p_V-\ADreview{\gamma_V}(t)p_V=s_V(t)$, with
$\ADreview{\gamma_V}=\alpha_V+\beta_Vu_V^\ast>0$ and
$s_V=p_N\lambda_N\kappa N_\infty(1-N_\infty)\theta_V>0$ for $t<T$. If
$J_V(t)=\exp[-\int_0^t\ADreview{\gamma_V}(s)\,ds]$, then $(J_Vp_V)'=J_Vs_V$. Backward integration from $p_V(T)=0$ yields
\[
p_V(t)=-J_V(t)^{-1}\int_t^T J_V(s)s_V(s)\,ds<0.
\]
For the lifestyle co-state, define
$\ADreview{\gamma_L}=\alpha_L+\beta_Lu_L^\ast$,
$s_L=p_N\lambda_N\kappa N_\infty(1-N_\infty)\theta_L$, and
$J_L(t)=\exp[-\int_0^t\ADreview{\gamma_L}(s)\,ds]$. Then
\[
p_L(t)=-J_L(t)^{-1}\int_t^T J_L(s)s_L(s)\,ds<0.
\]
The terminal equalities are the transversality conditions already established in Theorem~\ref{thm:pmp}.
\end{proof}

\begin{figure}[htbp]
\centering
\includegraphics[width=\textwidth]{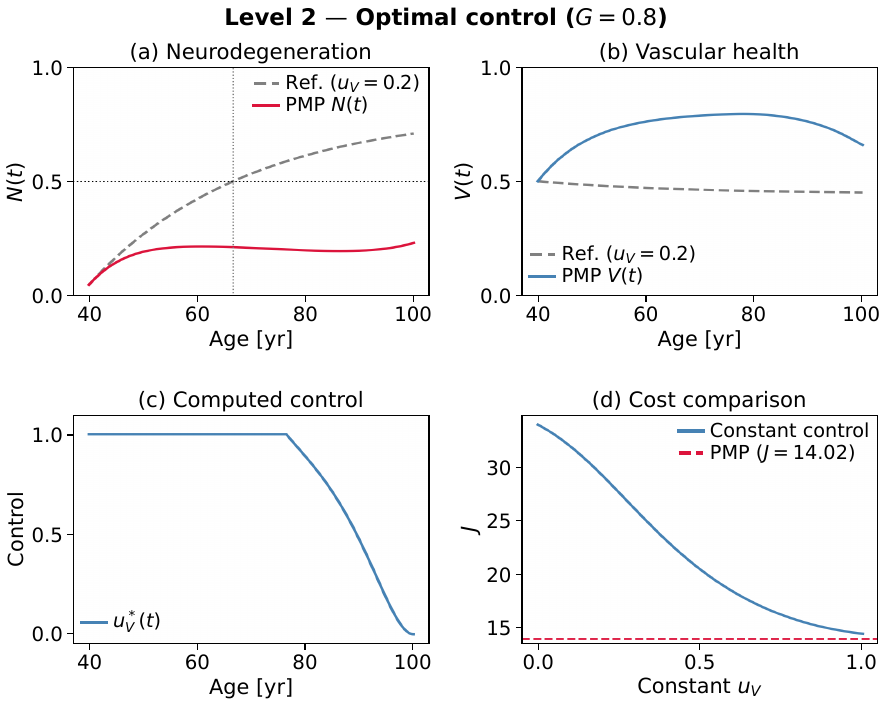}
\caption{Computed open-loop Level 2 Pontryagin extremal at $G=0.80$, $T=60$\,yr. (a)--(b) State trajectories compared with the reference constant control $u_V=0.2$. (c) Extremal control $u_V^\ast(t)$. (d) Cost comparison with constant-control comparators.}
\label{fig:l2opt}
\end{figure}

\begin{figure}[htbp]
\centering
\includegraphics[width=\textwidth]{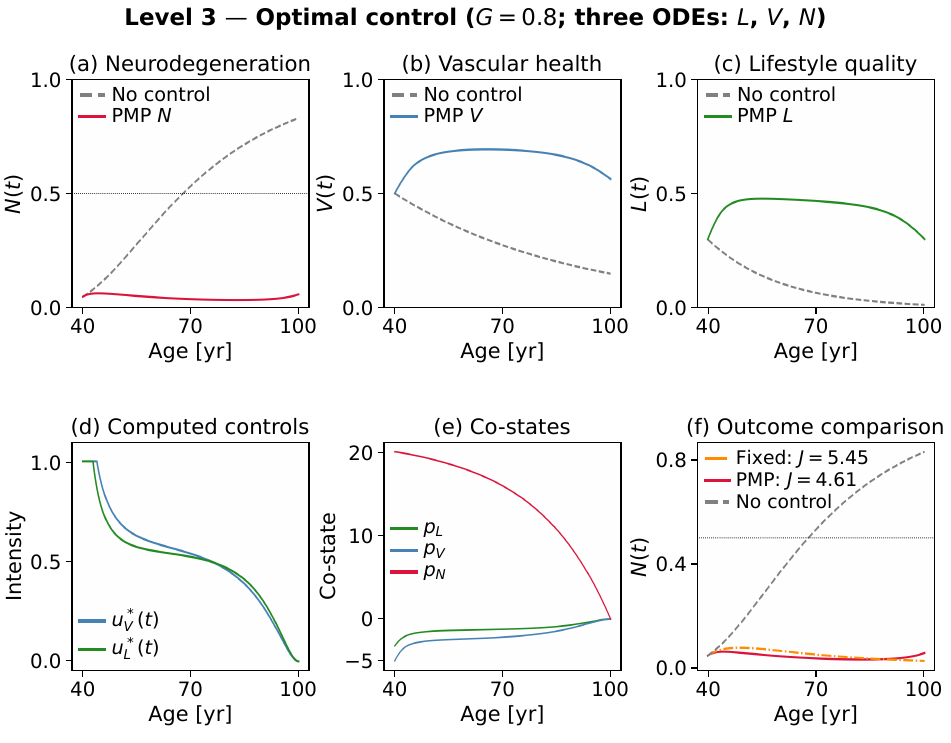}
\caption{Computed open-loop Level 3 dual-control Pontryagin extremal at $G=0.80$, $T=60$\,yr. Top: \ADreview{states $N$, $V$, and $L$} under computed and zero controls. Bottom: extremal controls $u_V^\ast$, $u_L^\ast$, co-states (with signs as in Corollary~\ref{cor:cosign}), and outcome comparison. The computed time-varying extremal has $J=4.61$, versus $5.45$ for the best constant-control comparator $(u_V,u_L)=(0.618,0.583)$ found numerically.}
\label{fig:l3opt}
\end{figure}

Figures~\ref{fig:l2opt} and \ref{fig:l3opt} display the computed open-loop extremals at $G = 0.80$ over a 60-year horizon. At Level 2, the extremal $u_V^\ast$ stays saturated at its upper bound for the first 36.5 years (61\% of the horizon) and then tapers smoothly to zero as the terminal co-state condition $p_V(T) = 0$ is approached. The resulting cost is $J = 14.02$, compared with $J = 14.49$ for the best constant comparator found by grid search, which is the fully saturated control $u_V \equiv 1$. The improvement is 3.2\%. At Level 3, the computed extremal achieves $J = 4.61$. The best constant-control comparator, found by Nelder--Mead optimization over $(u_V, u_L)$, is $(0.618, 0.583)$ with cost $J = 5.45$, giving a 15.4\% reduction in the cumulative burden-and-effort objective at this genotype, initial condition, and horizon. Collocation residuals are $9.91 \times 10^{-9}$ at Level 2 and $9.97 \times 10^{-9}$ at Level 3, confirming that the boundary value problem was solved to the requested tolerance. Time-varying schedules have been \ADreview{studied} in cancer chemotherapy \ADreview{\citep{Fister2000JMB}}; in the Alzheimer's-specific context, \citet{Hao2022} and \ADreview{\citet{Bulai2025}} also apply optimal control to ODE models of \ADreview{amyloid dynamics}.

In these two examples ($G=0.80$, $\alpha_u=0.05$, $T=60$\,yr, baseline initial conditions), the Level 3 gain is larger. We did not test why. At Level 3, the extremal holds $u_V$ and $u_L$ at saturation for only about 4.0 and 2.9 years, respectively, before entering interior arcs.

\subsection{Sensitivity}
\label{ssec:sens}

The protective coefficients $\theta_V$ and $\theta_L$ do not enter $N_\infty$ when $V = L = 0$, so their sensitivities would be identically zero at that reference. To compare all six free parameters on equal footing, we evaluate the analysis at a small non-zero reference with $V = L = 0.10$ fixed throughout the numerical integration\ADreview{, whereas variance-based global analyses vary inputs over their distributions} \citep{Saltelli2002,Saltelli2004}. These are fixed reference values, not the endogenous state trajectories from the ODE. For each parameter in turn, we apply a $\pm 25\%$ perturbation, recompute $W(G = 0.7)$ by the quadrature described in \S\ref{ssec:numerics}, and record the low-to-high swing.

Table~\ref{tab:sens} summarises the results. The genetic coefficient $\theta_G$ dominates with a swing of 26.24\,yr. The relaxation rate $\lambda_N$ comes second at 10.52\,yr, consistent with the closed-form scaling $W \propto \lambda_N^{-1}$ when clearance is \ADreview{zero}. The remaining four parameters each contribute a swing of at most 3.26\,yr. The clearance strength $\delta_N$ moves the window by only 0.36\,yr. The baseline window at this reference state is $18.90$\,yr.

The sensitivity ordering changes substantially when the reference shifts. At $V = L = 0$, the swings for $\theta_V$ and $\theta_L$ vanish exactly, and the top two positions reverse: $\lambda_N$ dominates at 9.49\,yr while $\theta_G$ swings only 4.17\,yr. The rank ordering is therefore not an intrinsic property of the model but reflects the intervention regime at the chosen reference point, and cannot be generalized beyond the specific parameter values studied here. This context-dependence of sensitivity rankings has been noted in related Alzheimer's ODE models \citep{Moravveji2025}.

\begin{table}[htbp]
\centering
\small
\begin{tabular}{@{}lrrrrr@{}}
\toprule
Parameter & low & $W$ at low (yr) & high & $W$ at high (yr) & Swing (yr) \\
\midrule
$\theta_G$   & 2.100  & 43.13 & 3.500  & 16.89 & 26.24 \\
$\lambda_N$  & 0.0300 & 25.53 & 0.0500 & 15.01 & 10.52 \\
$\kappa$     & 3.0    & 21.07 & 5.0    & 17.81 &  3.26 \\
$\theta_V$   & 1.500  & 18.46 & 2.500  & 19.45 &  0.99 \\
$\theta_L$   & 1.125  & 18.56 & 1.875  & 19.30 &  0.74 \\
$\delta_N$   & 0.0075 & 18.72 & 0.0125 & 19.08 &  0.36 \\
\bottomrule
\end{tabular}
\caption{Univariate sensitivity at $G = 0.7$ with $V = L = 0.10$ and baseline $W = 18.90$\,yr; columns are $\pm 25\%$ perturbations. The non-zero $\theta_V$ and $\theta_L$ \ADreview{swing entries are} a consequence of this reference choice and vanish at $V = L = 0$.}
\label{tab:sens}
\end{table}

\begin{figure}[p]
\centering
\includegraphics[width=\textwidth]{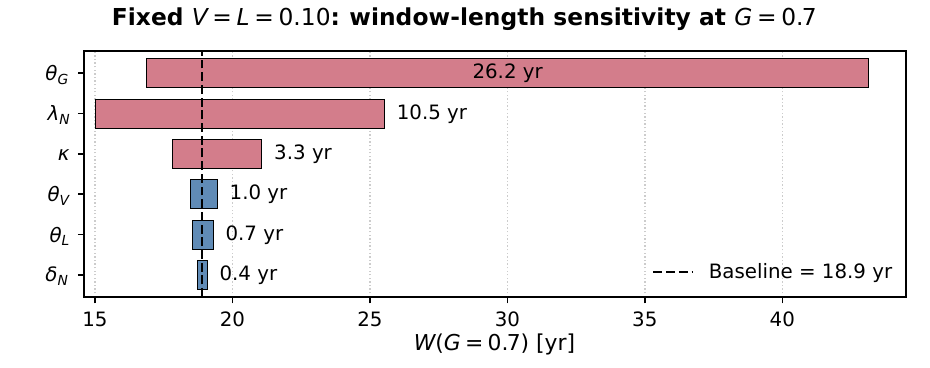}\\[3pt]
\includegraphics[width=\textwidth]{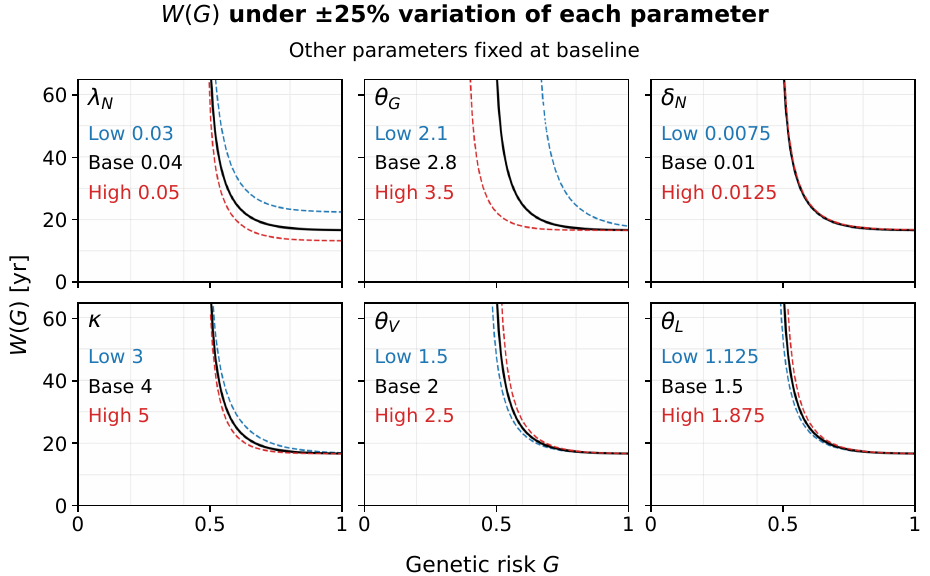}
\caption{Univariate sensitivity under $\pm25\%$ parameter changes at the reference $V=L=0.10$. Top: change in $W(G=0.7)$; the dashed line denotes the baseline $W = 18.90$\,yr. Bottom: $W(G)$ under low (\ADreview{blue}), baseline (black), and high (\ADreview{red}) values of the six parameters.}
\label{fig:sens}
\end{figure}

Across all twelve numerical perturbations, the computed $W(G)$ profile remains finite and strictly decreasing above the critical genotype at the reference state (about $0.488$ at the baseline parameters) and diverges as $G$ decreases to it. The location of this critical genotype changes (Figure~\ref{fig:sens}).

\section{Discussion}
\label{sec:disc}

This paper set out to characterize, in quantitative and mathematically rigorous terms, the window of time available for intervention before Alzheimer's disease progresses past the mild cognitive impairment proxy. The core result is a closed-form expression for that window as a function of a continuous genetic risk score, and the principal finding is a logarithmic singularity \ADreview{at which} the available time \ADreview{diverges} as the score approaches a critical threshold \ADreview{from above}. The scalar model is an exact reduction of the proposed cascade on its invariant manifold. We then examine how vascular and lifestyle protection affect the time to reach the threshold, how small noise perturbs that time, and how intervention schedules compare in terms of burden and control effort.

\subsection*{The prevention window and its singularity}

The logarithmic divergence of $W(G)$ as $G \downarrow G^\ast \mathrel{\ADreview{\approx}} 0.357$ (the clearance-free reference value; the Level 1 critical genotype with baseline clearance is $G_c \approx 0.363$) means that individuals with $G$ slightly above $G^\ast$ have a very long window, but it shrinks rapidly as $G$ rises. This complements the biomarker-based framing of \citet{Jack2010,Jack2013}, who \ADreview{suggested} that amyloid deposition \ADreview{may precede} symptoms by \ADreview{up to} two decades, and relates to \ADreview{the association of APOE$\varepsilon$4 and polygenic risk scores with disease risk} \citep{Bellenguez2022,Corder1993}. Our threshold $G^\ast$ is not a function of the genetic assay itself but of the model structure; it characterizes the genotype-dependent boundary at which the asymptotic burden crosses the threshold.

The cascade lumping theorem showed that the reduction to the Level 1 scalar model is exact on the invariant manifold of the proposed triangular cascade system. This connects our framework to the amyloid cascade hypothesis and to models of amyloid and tau dynamics and spread without requiring explicit amyloid or tau state variables in the reduced model \ADreview{\citep{Hardy2002,Fornari2019,Bertsch2021}}. The lumped coefficients absorb the cascade pathway parameters algebraically, retaining structural information about the cascade pathway through the explicit lumping relations. Off-manifold transients may still affect the first-passage time, particularly in the early phase of the trajectory. Models that have explicitly tracked \ADreview{amyloid or tau dynamics}, such as the PDE model of \citet{Hao2016} and the \ADreview{tissue and network} models of \citet{Bertsch2017,Bertsch2021,Bertsch2023}, motivate the cascade structure that we reduce to the Level 1 scalar equation.

\subsection*{Separatrices and coverage}

Figure~2 shows the terminal-threshold boundaries under equilibrated protection at Levels 2 and 3. Figure~3 shows the Level 2 initial states from which the burden stays strictly below $N_\mathrm{crit}$ for the entire 60-year horizon under maximal vascular control.  At the illustrative parameter values, the Level 2 maximum-control equilibrium $N_\infty^{\min,\mathrm{L2}}$ lies below $N_\mathrm{crit}$ when $G < G^\ast_{\mathrm{L2}} = 13/14 \approx 0.929$; this is the clearance-free ($\delta_N=0$) equilibrium critical genotype at which $N_\infty = N_\mathrm{crit}$. With baseline clearance $\delta_N = 0.01$, the actual equilibrium $N^\ast$ equals $N_\mathrm{crit}$ at $G \approx 0.934$. The SPRINT MIND trial motivates including vascular protection: it found a significant reduction in mild cognitive impairment incidence, while the reduction in probable dementia did not reach statistical significance \citep{SPRINT2019}. Epidemiological estimates indicate that vascular risk factors account for a meaningful share of attributable dementia risk \citep{Livingston2020,Livingston2024}. At Level 3, adding lifestyle control shifts the equilibrium below $N_\mathrm{crit}$ for all $G \in [0,1]$ at these parameter values, because the Level 3 critical genotype $G^\ast_{\mathrm{L3}} \approx 1.258$ lies above the modelled range. The FINGER trial, which demonstrated measurable cognitive benefits from multidomain lifestyle intervention in an at-risk elderly population \citep{Ngandu2015}, motivates the inclusion of a lifestyle-protection channel in the model.

The threshold structure of these results parallels the basin-of-attraction boundaries studied in \ADreview{population dynamics} \citep{Strogatz2018,Kuznetsov2004}. In this numerical example, Figure~\ref{fig:rescuable_basin} shows that the rescuable basin boundary $V_{\min}(N)$ is upward-sloping \ADreview{where positive}: \ADreview{in this region,} initial states with higher neurodegeneration require a correspondingly higher initial vascular state to remain below the threshold under maximum vascular control over the 60-year horizon.

\subsection*{Optimal control and time-varying intervention}

In the numerical example, the computed time-varying schedules attained lower objective values than the constant comparators in both scenarios. At Level 2, the extremal saturates at $u_V = 1$ for the first 36.5 years (61\% of the horizon); the best constant control is also the saturated value, so the gain from time-varying scheduling is 3.2\%. At Level 3, the best constant pair $(u_V, u_L) = (0.618, 0.583)$ sits inside the control-space interior, and the computed extremal achieves a 15.4\% reduction in the cumulative burden-and-effort objective.

Along the computed extremal, the protective co-states satisfy $p_V, p_L < 0$ for $t < T$ and vanish at $T$; $p_N > 0$ for $t < T$. These signs hold in general under the conditions of Corollary~\ref{cor:cosign}: the neurodegeneration state carries positive marginal cost and both protective states carry negative marginal cost throughout the interior of the horizon, so increasing either \ADreview{protective state at fixed controls} always reduces the cumulative objective. \ADreview{The trade-off between intervention costs and disease burden also arises in biological control models and in studies of epidemic intervention timing} \citep{LenhartWorkman2007,WangWangLee2027AMM}. These conclusions are model-derived; translating them to clinical practice would require fitting the model to patient data and embedding the control problem within an adaptive protocol.

\subsection*{Stochastic perturbations and robustness}

The $L^2$ comparison theorem and the first-passage stability corollary together show that the deterministic window $W$ is stable to small biological noise \ADreview{under} the \ADreview{corollary's crossing conditions}. The Skorokhod reflected system, with its mixed reflecting--absorbing boundary conditions, satisfies a dissipative Itô inequality that the Burkholder--Davis--Gundy inequality then converts into pathwise maximal bounds \ADreview{in expectation} \citep{RevuzYor1999,KaratzasShreve1991,IkedaWatanabe1989}. At the baseline noise level $\sigma_N = 0.010$, the square root of the theoretical $L^2$ bound is $0.037$ at Level 1, confirming that the stochastic paths remain close to the deterministic reference in mean square \ADreview{before absorption}. The Monte Carlo results in Table~\ref{tab:sde} show that \ADreview{the conditional median passage time tracks the deterministic window closely for $G\ge 0.5$, but at $G=0.4$ and $\sigma_N=0.020$ it is 36.47 years versus a deterministic 43.13 years}. At $G=0.4$ and $\sigma_N=0.010$, the conditional interquartile range is already 9.57 years, indicating that dispersion is not confined to the highest noise level.

Stochastic models of disease progression have been used in various forms across the mathematical biology literature, \ADreview{including epidemic models that use stochastic differential equations, a framework also used in continuous-time stochastic control} \citep{Pham2009,Oksendal2003,Allen2008}. Our contribution here is to combine the Skorokhod reflection approach with an absorbing terminal state, which is biologically appropriate given the irreversibility of end-stage neurodegeneration. This construction preserves the standard Itô calculus on the interior while accurately representing the boundary behavior. The first-passage stability corollary extends this to a probabilistic statement about how noise shifts the onset time, with the bound decaying to zero as $\sigma \to 0$.

\subsection*{Sensitivity analysis and parameter priority}

The sensitivity analysis ranks $\theta_G$ as the dominant parameter \ADreview{at the reference $V=L=0.10$}, with a full low-to-high swing of 26.24 years at $G = 0.7$. The relaxation rate $\lambda_N$ comes second at 10.52 years, consistent with the closed-form scaling $W \propto \lambda_N^{-1}$ when clearance is \ADreview{zero}. The clearance strength $\delta_N$ has a swing of only 0.36 years. Notably, when the reference state shifts from the two-channel engaged configuration to the \ADreview{unprotected} baseline \ADreview{($V = L = 0$)}, the ranking of $\theta_G$ and $\lambda_N$ reverses, illustrating that parameter importance depends on the intervention context. The relative influence of the remaining parameters should not be generalized beyond the conditions of this analysis\ADreview{, given the diversity of Alzheimer's models and the dependence of sensitivity rankings on the outcome studied} \citep{Moravveji2024Review,Moravveji2025}.

The context-dependence of the sensitivity ordering is itself a notable finding. When the reference is shifted to $V = L = 0$, the top two parameters reverse: $\lambda_N$ dominates and $\theta_G$ drops sharply. This means that \ADreview{at the unprotected reference}, the speed of disease progression matters more than the \ADreview{genetic coefficient}. \ADreview{At the protected reference}, the \ADreview{genetic coefficient has} the \ADreview{larger swing}. \ADreview{Global sensitivity methods can assess how parameter importance varies across a wider input range and quantify contributions from interactions} \citep{Saltelli2002,Saltelli2004,Saltelli2010,Marino2008}.

\subsection*{Model limitations and future directions}

Several simplifications deserve comment. First, the genetic risk score $G$ is treated as a fixed scalar. Real polygenic risk scores are noisy estimates of a continuous underlying quantity, and their measurement error will affect \ADreview{the prevention window}. A natural extension would model $G$ as a random variable and study how its distribution translates to a distribution over windows. Second, the model uses a single compartment for neurodegeneration and does not represent the spatial spread of pathology across brain regions. Network-based formulations that treat the connectome as a substrate for \ADreview{amyloid-$\beta$ or tau propagation} have made considerable progress on this problem \citep{Bertsch2023,Brennan2025,Fornari2019}. \ADreview{A} natural next step would be to embed our level structure into a graph model, with the Level 1 dynamics replicated at each node and coupling terms representing axonal spread.

Third, the additive structure of vascular and lifestyle protection in the sigmoid argument is a parsimony assumption. Interaction effects between protective domains are plausible, and fitting the model to longitudinal cohort data would reveal whether a purely additive specification is adequate or whether interaction terms are needed. Fourth, the optimal control problem uses a quadratic penalty on control effort\ADreview{, one way of balancing treatment burden against benefits in biological control models} \citep{Hao2022,LenhartWorkman2007}. \ADreview{This penalty is analytically convenient but may} not capture the actual costs of clinical interventions, which often have fixed setup costs, diminishing marginal returns at high intensity, and adherence dynamics that play out over months rather than years. A more realistic cost structure might include a fixed cost for initiating intervention and a time-varying efficacy function calibrated to trial data.

Fifth, the stochastic model uses additive Gaussian noise, which provides tractable $L^2$ bounds but does not capture the intermittent, heavy-tailed fluctuations that may arise from, for example, acute vascular events or inflammatory episodes. Extensions to Lévy-driven noise or to Markov-switching models would require different comparison techniques but might be better suited to capturing the episodic character of \ADreview{real disease trajectories}. Finally, the sensitivity analysis uses a univariate perturbation scheme, which is appropriate for a first characterisation but does not capture interaction effects between parameters. A global Sobol-index analysis \citep{Sobol2001,Saltelli2010} would reveal which parameter combinations jointly drive the window, and this would be a natural follow-on study.

Despite these limitations, the framework developed here provides a tractable account of how genetic risk, vascular health, and lifestyle quality combine to determine the length of the prevention window in Alzheimer's disease. The logarithmic singularity at $G^\ast$, the cascade lumping theorem, the separatrix geometry, and the Pontryagin control structure together give a mechanistic picture grounded in explicit analytic results. Future work that fits these components to individual patient data and extends the model to spatial brain networks would bring this picture closer to clinical application.

\section{Conclusion}
\label{sec:conc}

In the clearance-free Level 1 model, the first-passage time diverges logarithmically as genetic risk approaches the critical value from above. With time-dependent protection, the initial burden and the buildup of protection determine whether the trajectory reaches the threshold within the observation period. At the illustrative parameter values, sustained maximal combined protection keeps the limiting burden below the threshold throughout the modelled risk range. In the scheduling example, the computed time-varying dual-control schedule lowered the burden-and-effort objective by 15.4\% relative to the best constant pair found numerically.

\bibliographystyle{unsrtnat}
\bibliography{alzheimer_references}

\end{document}